\RequirePackage{etex}
\documentclass[letter]{aa}     

\usepackage{graphicx}
\usepackage{txfonts}
\usepackage{lipsum}
\usepackage{xcolor}
\usepackage{subcaption}         
\usepackage{lscape}             
\usepackage{placeins}           
                                
\begin{document}
\title{Do black holes in binaries and in isolation differ in mass? Probing core collapse with Gaia DR4 and microlensing}

%

\author{
Aleksandra Olejak\inst{1}
\thanks{Corresponding author: aolejak@camk.edu.pl}
\and Łukasz Wyrzykowski \inst{2,3,4} 
\and Alicja Pucek \inst{2}
}
\titlerunning{Black hole masses in binaries and in isolation}
\authorrunning{Olejak et al.}
\institute{
 Nicolaus Copernicus Astronomical Center, Polish Academy of Sciences, ul. Bartycka 18, 00-716 Warsaw, Poland
 \and
 Astronomical Observatory, University of Warsaw, Al. Ujazdowskie
4, 00-478 Warsaw, Poland 
\and
    \label{aff:NCBJ}Astrophysics Division, National Centre for Nuclear Research, Pasteura 7, 02-093, Warsaw, Poland
    \and
    \label{aff:NOA}National Observatory of Athens, IAASARS, 
Ioannou Metaxa and Vasileos Pavlou GR-15236 Athens, Greece
}

   \date{Received}

 
  \abstract
{The fourth \textit{Gaia} data release (DR4) provides an unprecedented opportunity to compare the masses of black holes (BHs) in binaries and in isolation. The observational sample comprises 26 BH candidates in binaries, five isolated BHs candidates identified through microlensing (two confirmed BHs and three candidates), and three additional lower-confidence candidates. BHs in binaries exhibit a median mass of $\widetilde{M}\approx9\,M_\odot$, reminiscent of the mass peak inferred from gravitational-wave observations. The mass distribution of isolated BHs remains poorly constrained due to small sample sizes and large mass uncertainties.}
{We investigate whether the observed mass distributions of dormant BHs in binaries and BHs detected through microlensing differ, and explore the possible implications for compact-object formation and massive binary evolution.}
{We compare the observed mass distributions with population-synthesis predictions for BHs retained in binaries, released through binary disruption, and formed through single-star evolution, adopting different core-collapse and natal-kick prescriptions.}
{Models allowing compact-object formation within the lower mass gap and adopting fallback-modulated natal kicks predict lower masses for BHs released through binary disruption than for those retained in binaries. Removing fallback modulation of natal kicks reverses this trend, with BHs released through binary disruption having comparable or higher characteristic masses than those retained in binaries, depending on progenitor metallicity.}
{The conservative microlensing sample shows little evidence for distinct mass distributions and is better reproduced by models without fallback modulation of natal kicks, whereas the extended sample favours models with fallback-dependent kicks. The apparent dearth of compact objects within the lower mass gap in binaries may partly reflect preferential binary disruption rather than an intrinsic deficit in the birth mass distribution.}


   \maketitle
\nolinenumbers

\section{Introduction}

The past decade has opened new observational windows onto populations of stellar-mass compact objects. Gravitational-wave (GW) detections of merging compact binaries \citep{LVKcatlog2026,LVKproprties2026} have complemented traditional electromagnetic observations of accreting black holes (BHs) and neutron stars (NSs) in X-ray binaries \citep[e.g.,][and references therein]{Cesares2014, Zdziarski2026, Rocha2026}. More recently, astrometric measurements with \textit{Gaia} \citep{GAIA2016,GAIA2018,GAIA2023, Mazeh2026} have enabled us to probe a previously largely inaccessible population of dormant BHs in non-interacting binaries, while gravitational microlensing observations are beginning to reveal a population of isolated BHs \citep{Sahu2022,Lam2022,Mroz2022,Wyrzykowski2026,Kaczmarek2026}. Together, these complementary observational techniques offer an unprecedented opportunity to probe subpopulations of stellar remnants with different evolutionary histories, providing new constraints on massive star evolution, binary interactions, and compact-object formation.

The Milky Way is expected to host of the order of $10^8$ stellar-mass BHs \citep{Shapiro1983,vandenHeuvel1992,Olejak2020}. Although the majority of their massive stellar progenitors are born in binary or higher-order multiple systems \citep{Sana1207,Moe_2017}, most Galactic BHs are predicted to reside in isolation, largely as a consequence of binary disruption during core collapse and stellar mergers \citep{Olejak2020,VignaGomezRamirezRuiz2023,Wagg2026,Kiato2026}. The mass distributions of isolated BHs and those residing in binaries may differ from the underlying compact-object birth mass distribution. Instead, they may be shaped by previous binary interactions, including mass transfer and stellar mergers, as well as by the conditions determining binary survival during compact-object formation.

Early observations of Galactic X-ray binaries suggested a lower mass gap between NSs and BHs at approximately $2.5$--$5\,M_{\odot}$ \citep{Bailyn1998,Ozel2010}. Despite recent GW and electromagnetic detections of candidates within this range \citep[e.g.,][]{Gelino2003,Abac2024,Wang2024,Rocha2026}, their abundance remains apparently suppressed in binary populations. Both \textit{Gaia} and GW observations suggest a characteristic BH mass peak near $9$--$10\,M_{\odot}$ \citep{LVKproprties2026}, while \citet{Rocha2026} infer a Gaussian mass distribution centred at $7.74\,M_{\odot}$ for Galactic low-mass X-ray binaries (LMXBs). Whether these features reflect compact-object formation physics or binary evolution and survival remains unclear.

The sample of 26 dormant BH candidates from the fourth \textit{Gaia} data release (DR4) \citep{Mazeh2026}, together with new BH candidates identified through microlensing \citep{Wyrzykowski2026, Kaczmarek2026}, offers a new perspective on this problem. In this Letter, we investigate whether the mass distributions of BHs in binaries and in isolation differ. Next, using population-synthesis calculations, we explore whether such differences naturally arise from the interplay between massive binary evolution and compact-object formation, focusing on how fallback-dependent natal kicks shape BH mass distributions through mass-dependent binary survival.

\begin{figure}[ht]
   \centering
   \includegraphics[width=0.9\hsize]{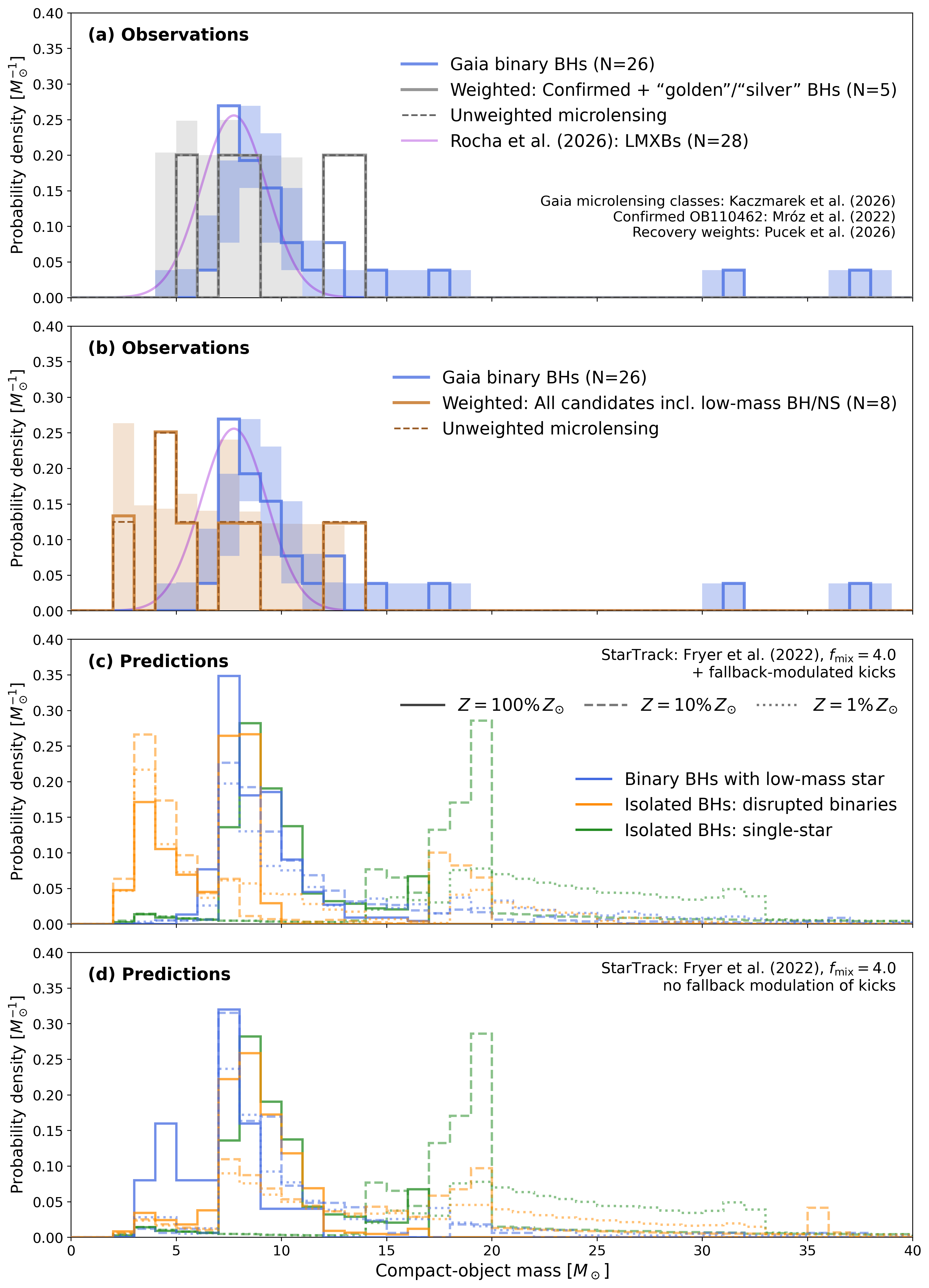}
   \caption{Comparison of observed and predicted Galactic BH mass distributions. {Panels (a) and (b):} BH candidates in \textit{Gaia} binaries (blue; 26 objects), compared with the conservative (silver; 5 objects) and extended (bronze; 8 objects) microlensing samples, respectively. Solid and darker dashed lines show the weighted \citep{Pucek2026} and unweighted microlensing distributions. Shaded regions indicate the 16th--84th percentile intervals from Monte Carlo realizations (Appendix~\ref{app:MonteCarlo}). The purple curve shows the LMXB distribution of \citet{Rocha2026}. {Panels (c) and (d):} Intrinsic \texttt{StarTrack} predictions for BHs retained in binaries with low-mass stellar companions ($M_{\rm comp}<2\,M_\odot$; blue), released through binary disruption (orange), and formed through single-star evolution (green). Solid, dashed, and dotted lines correspond to $Z/Z_\odot=1$, $0.1$, and $0.01$, respectively. Panels (c) and (d) adopt natal kicks with and without fallback modulation, respectively.}
   \label{fig_mass_distribution}
\end{figure}

\begin{figure}[ht]
   \centering
   \includegraphics[width=0.8\hsize]{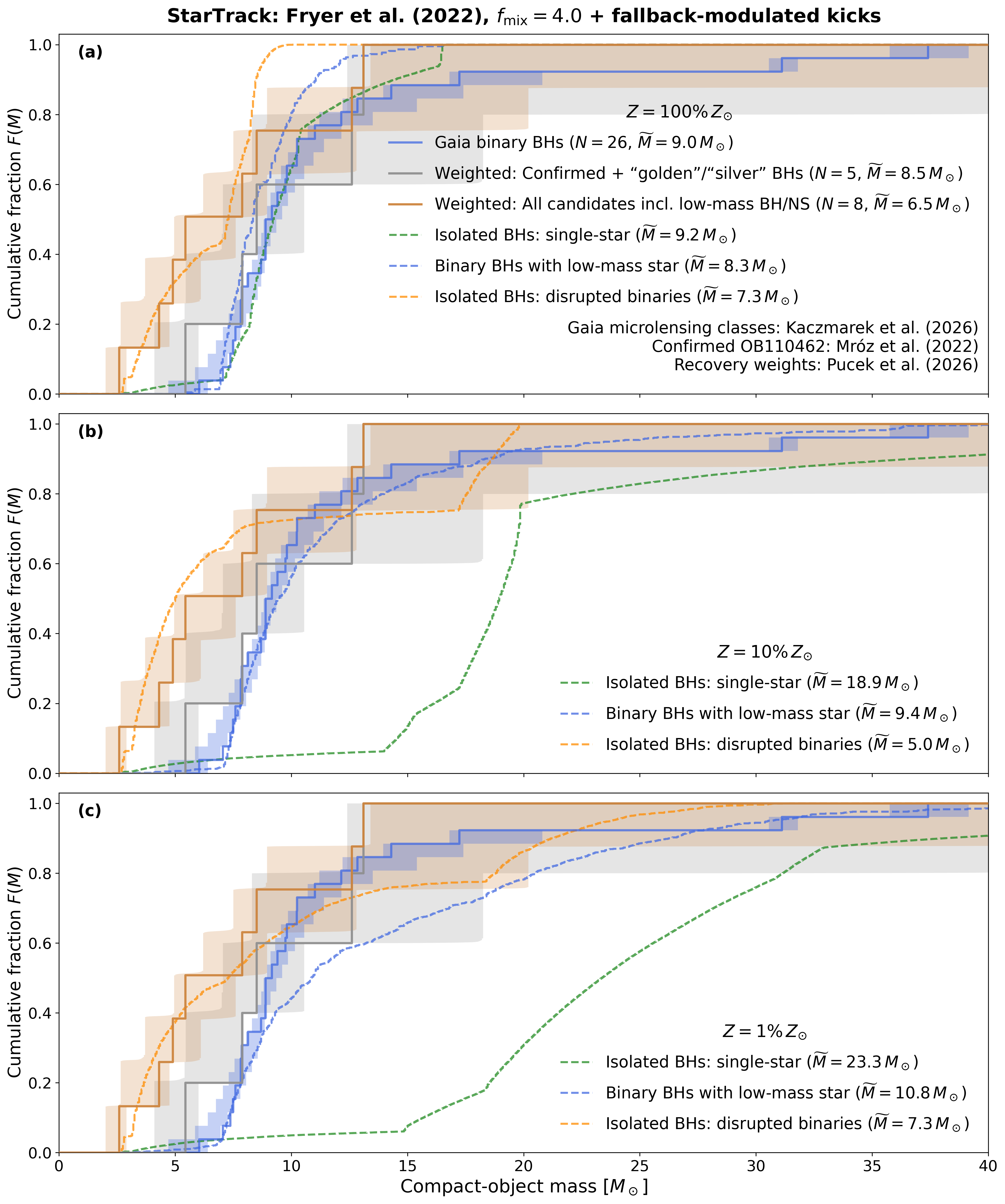}
   \caption{
   Comparison of the observed (solid lines) and predicted (dashed lines) 
   cumulative BH mass distributions at three progenitor metallicities: 
   $Z/Z_\odot=1$ (top), $0.1$ (middle), and $0.01$ (bottom).
   The observed distributions include BHs in \textit{Gaia} binaries (blue), 
   the conservative microlensing sample (silver), and the extended 
   microlensing sample (bronze).
   Both microlensing distributions are weighted by the inverse of the 
   mass-dependent joint mass–distance recovery fractions of \citet{Pucek2026}.
   Shaded regions indicate the 16th--84th percentile intervals obtained 
   from Monte Carlo realizations. The \texttt{StarTrack} predictions adopt the fiducial 
   core-collapse prescription of Fryer et al. (2022) with $f_{\rm mix}=4.0$ and fallback-modulated natal kicks. Colours follow the conventions of Fig.~\ref{fig_mass_distribution}.
   }
   \label{fig_mass_distribution_cdf}
\end{figure}

\begin{figure}[ht]
   \centering
   \includegraphics[width=0.8\hsize]{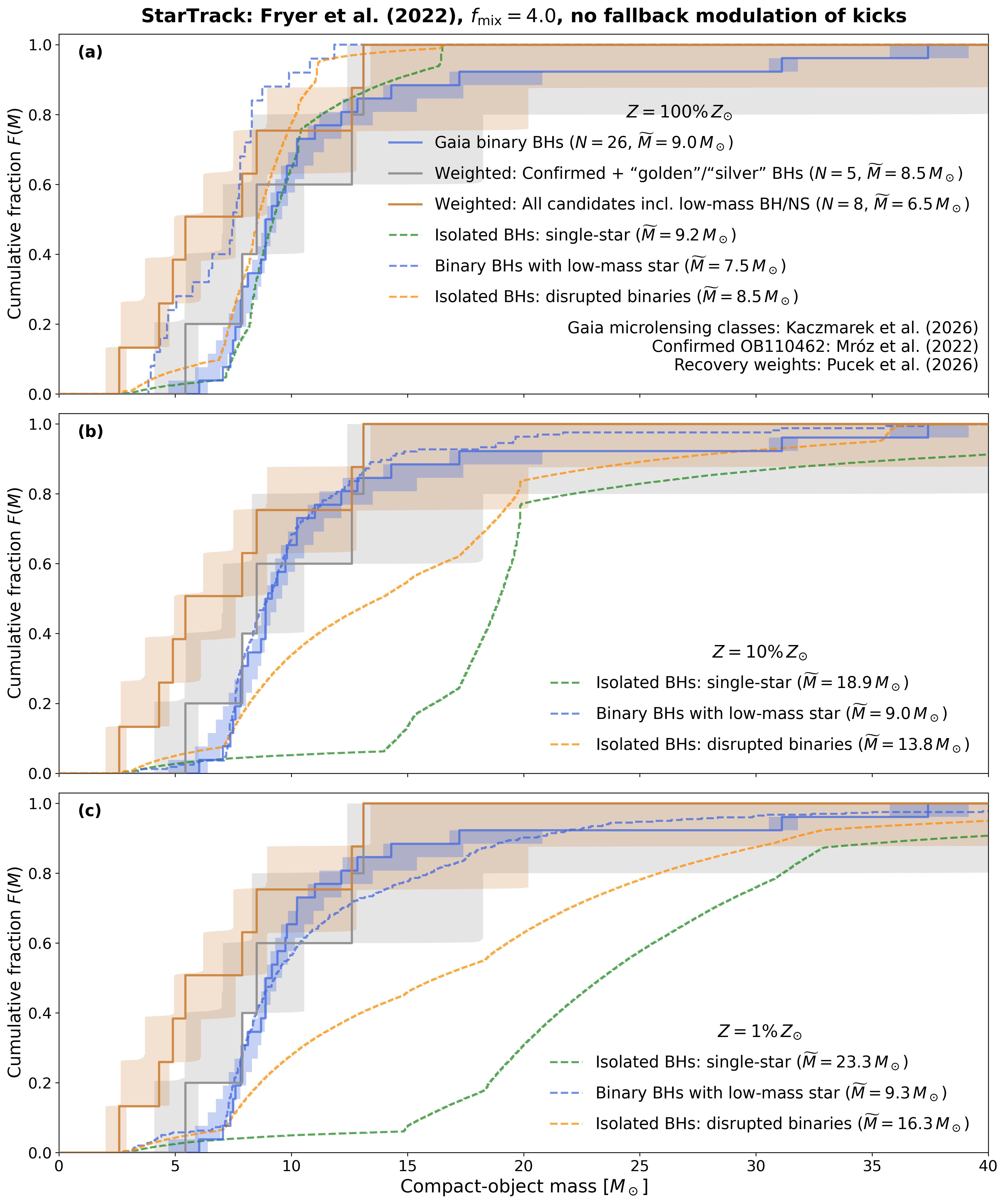}
   \caption{
   Same as Fig.~\ref{fig_mass_distribution_cdf}, but for the 
   \texttt{StarTrack} model in which BH natal kicks are not reduced 
   by fallback.
   }
   \label{fig_mass_distribution_cdf_no_fb}
\end{figure}

\section{Method}

We use the {\tt StarTrack} population-synthesis code \citep{Belczynski2008,Belczynski2020} to evolve single and binary stars at three metallicities: $Z/Z_\odot=1$, $0.1$, and $0.01$ where $Z_\odot = 0.02$ \citep{Andres1989}. Our two reference models adopt the core-collapse prescription of \citet{Fryer2022} as implemented in \citet{Olejak2022}, with $f_{\rm mix}=4.0$ and $M_{\rm crit}=4.75\,M_\odot$, but differ in their treatment of BH natal kicks. Kick velocities are drawn from a Maxwellian distribution with $\sigma=265\,{\rm km\,s^{-1}}$ \citep{Hobbs2005} and are either reduced according to the fallback fraction \citep{Fryer2012} or applied without fallback modulation. The adopted core-collapse prescription favours the emergence of the $\sim10\,M_\odot$ BH mass peak inferred from GW observations \citep{LVKproprties2026} through both isolated binary and hierarchical triple evolution \citep{OlejakStegmann2026,StegmannOlejak2026}. Alternative core-collapse prescriptions are explored in Appendix~\ref{app:SN_engines}.

To facilitate the formation of \textit{Gaia}-like BH binaries, which are difficult to reproduce under standard binary-evolution assumptions \citep{Chawla2025,Mapelli2026}, we follow \citet{Olejak2026}, assuming that 90\% of the mass lost during non-conservative mass transfer carries the donor's specific orbital angular momentum and the remaining 10\% that of the accretor's. The initial conditions and predicted orbital properties (periods, eccentricities) are presented in Appendix~\ref{app:orbital_properties}. The predicted distributions are intrinsic, without accounting for observational selection effects.

Alongside the 26 \textit{Gaia} dormant BH binaries \citep{Mazeh2026}, we consider a conservative microlensing sample of five BH candidates (two confirmed BHs and three ``silver'' candidates) and an extended sample including three additional ``bronze'' candidates \citep{Kaczmarek2026}. Observed distributions are constructed from reported central mass estimates, with shaded 16th--84th percentile intervals derived from $10^4$ Monte Carlo realizations propagating individual mass uncertainties (see Appendix~\ref{app:MonteCarlo}). We additionally weight the microlensing mass distributions by the inverse of the mass-dependent joint mass--distance recovery fractions of \citet{Pucek2026}, requiring both parameters to be recovered within 20\% of their injected values. This correction has only a minor impact, as the recovery fractions remain nearly constant across most of the BH mass range considered here. 

\section{Results}

Figures~\ref{fig_mass_distribution}-\ref{fig_mass_distribution_cdf_no_fb} compare the observed mass distributions of Galactic BH candidates with population-synthesis predictions for three progenitor metallicities and two natal-kick prescriptions.

Based on the reported central mass estimates, the unweighted median masses of BHs in \textit{Gaia} binaries and those in the conservative and extended microlensing samples are $9.03$, $8.50$, and $6.66\,M_\odot$, respectively. Accounting for individual mass measurement uncertainties through Monte Carlo realizations and applying the recovery-efficiency weights to the microlensing samples, we obtain median masses of $9.09^{+0.32}_{-0.24}\,M_\odot$, $8.12^{+2.39}_{-1.14}\,M_\odot$, and $6.67^{+1.47}_{-1.11}\,M_\odot$, respectively. The median mass of BHs in binaries exceeds that of the microlensing population in $72.4\%$ of realizations for the conservative sample and in $93.0\%$ for the extended sample, with corresponding median mass differences of $1.00^{+1.19}_{-2.37}\,M_\odot$ and $2.44^{+1.18}_{-1.49}\,M_\odot$. The fraction of objects with masses below $8\,M_\odot$ increases from $27\%$ for BHs in binaries to $40.5\%$ and $63.2\%$ for the conservative and extended microlensing samples, respectively. The corresponding Kolmogorov--Smirnov distances are $D=0.41^{+0.13}_{-0.11}$ and $D=0.51^{+0.12}_{-0.13}$. The recovery-efficiency weighting \citep{Pucek2026} has only a minor impact on these statistics. The conservative sample provides little evidence for distinct mass distributions. Including lower-confidence microlensing candidates reveals a more pronounced difference, with isolated compact-object candidates preferentially populating the lower-mass range.

Turning to the population-synthesis predictions, models adopting fallback-modulated natal kicks naturally predict systematically lower masses for BHs released through binary disruption than for those retained in binaries, across all three progenitor metallicities. Their median masses are $7.3$, $5.0$, and $7.3\,M_\odot$ at $Z/Z_\odot=1$, $0.1$, and $0.01$, respectively, compared to $8.3$, $9.4$, and $10.8\,M_\odot$ for BHs retained in binaries with low-mass stellar companions. These predictions are qualitatively consistent with the extended microlensing sample. The separation between the two evolutionary populations arises from the preferential disruption of binaries hosting lower-mass BHs, which receive larger natal kicks in fallback-dependent prescriptions, while previous mass-transfer episodes further shape the mass distribution of surviving systems.

Removing fallback modulation of BH natal kicks reverses the predicted mass dependence. The median masses of BHs released through binary disruption increase to $8.5$, $13.8$, and $16.3\,M_\odot$, while those of BHs retained in binaries decrease to $7.5$, $9.0$, and $9.3\,M_\odot$, respectively. At solar metallicity, the predicted mass distribution of disrupted BHs is qualitatively consistent with the conservative microlensing sample, whereas at subsolar metallicities it shifts towards substantially higher masses than observed. Future constraints on the progenitor metallicities of the observed populations will enable a more meaningful comparison. Although removing fallback modulation strongly suppresses the survival of BH binaries with low-mass companions, larger natal kicks may help explain the relatively high eccentricities of \textit{Gaia} BH binaries (Appendix~\ref{app:orbital_properties}). This highlights the importance of jointly considering mass distributions, relative abundances, and orbital properties when constraining BH natal kicks.

BHs formed through single-star (or non-interacting) evolution exhibit a considerably stronger metallicity dependence, with median masses increasing from $9.2\,M_\odot$ at solar metallicity to $18.9\,M_\odot$ and $23.3\,M_\odot$ at $0.1\,Z_\odot$ and $0.01\,Z_\odot$, respectively. At subsolar metallicities, their mass distributions are substantially shifted towards higher masses relative to both observed populations. However, this trend depends on the adopted core-collapse prescription. Delayed SN engines predict lower BH masses (see Appendix~\ref{app:SN_engines}). In contrast, BHs retained in binaries exhibit a weaker metallicity dependence under both natal-kick prescriptions, highlighting the role of previous binary interactions in shaping their mass distribution.

\section{Discussion and Summary}

The comparison of the emerging \textit{Gaia} DR4 and microlensing populations reveals that the evidence for distinct BH mass distributions remains sensitive to the adopted microlensing sample. While the conservative sample exhibits masses similar to those of BHs in binaries, the extended sample suggests a higher relative abundance of low-mass compact objects among isolated candidates. Preferential binary disruption of lower-mass BHs under fallback-dependent natal-kick prescriptions has been predicted by previous studies \citep{Olejak2020,VignaGomezRamirezRuiz2023,Wagg2026,Kiato2026}. The emerging observational samples now offer an opportunity to test these predictions. Confirming or ruling out the low-mass microlensing BH candidates could provide valuable constraints on the role of fallback in determining BH natal kicks and on the origin of the lower mass gap. Future measurements of the velocities, relative abundances, and environments of BHs will provide complementary constraints on natal-kicks beyond those inferred from their mass distributions alone.

In Appendix~\ref{app:SN_engines}, we further explore the sensitivity of our predictions to several variants of the core-collapse prescriptions by \citet{Fryer2022,Fryer2012}. We note, however, that alternative core-collapse models and explanations for the origin of the $\sim9$--$10\,M_\odot$ BH mass peak have been proposed \citep[e.g.,][]{Patton2020,MandelMuller2020,Schneider2021,Janka2024,Burrows2025}.

Previous binary interactions play an important role in shaping BH mass distributions. Under standard assumptions for angular momentum loss during mass transfer, surviving wide BH binaries predominantly originate from non-interacting systems, exhibiting longer orbital periods and higher BH masses \citep{Chawla2025}, resembling in properties those predicted by single-star evolution \citep[e.g.,][]{Olejak2020,Kiato2026}. Non-standard angular momentum loss prescriptions facilitate the formation of wide BH binaries \citep{Olejak2026,Mapelli2026}, bringing their orbital separations and characteristic BH masses into closer agreement with \textit{Gaia} observations. The model without fallback modulation produces moderate and high eccentricities, comparable to those of some observed dormant BH binaries, whereas fallback-modulated kicks yield an excess of nearly circular systems (Appendix~\ref{app:orbital_properties}). The remaining discrepancies may reflect uncertainties in natal kicks, orbital circularization, and eccentric mass transfer, or contributions from alternative formation channels. While we focus on isolated binary evolution, dynamical interactions may also contribute to the observed population of dormant binaries \citep{Rastello2023,Pina2026b,ElBadry2026}. Moreover, stellar and compact-object mergers may contribute a substantial, potentially comparable fraction of the isolated BH population to that originating from binary disruption \citep{Olejak2020,Wagg2026,Kiato2026}. Although the evolution of stellar merger products remains poorly understood, simplified prescriptions predict similar or higher BH masses than those from single-star evolution \citep{Olejak2020}. 

Observational selection effects may further shape the inferred differences. Although the astrometric signature depends weakly on BH mass ($\alpha\propto M_{\rm BH}^{1/3}$ at fixed period and distance for low-mass companions), detectability also depends on orbital properties, companion luminosity, and astrometric precision \citep{Nagarajan2025}. Moreover, the \textit{Gaia} DR4 candidate selection criteria may preferentially exclude lower-mass BHs \citep{Mazeh2026}. At fixed lens--source geometry, the microlensing event rate scales as $\Gamma\propto M_{\rm BH}^{1/2}v_\perp$. Larger natal kicks may thus enhance the representation of low-mass BHs released through binary disruption \citep{Sartore2010}. The net bias also depends on event durations, Galactic redistribution, and survey and parameter recovery efficiencies \citep{Koshimoto2024,Pucek2026}. Our weighting accounts approximately for mass-dependent parameter recovery, rather than the full observational selection function.

\begin{acknowledgements}
A.O. acknowledges support from the Polish National
Agency for Academic Exchange (NAWA) through the Polish Returns Programme,
grant no. BPN/PPO/2025/1/00007/U/00001 and from the National Science Centre, Poland (NCN), through OPUS 30 (grant no. 2025/59/B/ST9/01180). 
{\L}.W. acknowledges support from the European Union's Horizon Europe Research and Innovation programme ACME under grant agreement No 101131928 and the Polish National Science Centre DAINA grant No 2024/52/L/ST9/00210.\\
Software: Python matplotlib \citep{Hunter2007}.\\
Data availability: For any questions or assistance with reproducing the results, please contact the corresponding author (A.O.).

\end{acknowledgements}

\bibliographystyle{aa}
\bibliography{lib}

@ARTICLE{Fryer2012,
       author = {{Fryer}, Chris L. and {Belczynski}, Krzysztof and {Wiktorowicz}, Grzegorz and {Dominik}, Michal and {Kalogera}, Vicky and {Holz}, Daniel E.},
        title = "{Compact Remnant Mass Function: Dependence on the Explosion Mechanism and Metallicity}",
      journal = {\apj},
         year = 2012,
        month = apr,
       volume = {749},
       number = {1},
          eid = {91},
        pages = {91},
          doi = {10.1088/0004-637X/749/1/91},
archivePrefix = {arXiv},
       eprint = {1110.1726},
 primaryClass = {astro-ph.SR},
       adsurl = {https://ui.adsabs.harvard.edu/abs/2012ApJ...749...91F}
}

@ARTICLE{Belczynski2020,
       author = {{Belczynski}, K. and {Klencki}, J. and {Fields}, C.~E. and {Olejak}, A. and {Berti}, E. and {Meynet}, G. and {Fryer}, C.~L. and {Holz}, D.~E. and {O'Shaughnessy}, R. and {Brown}, D.~A. and {Bulik}, T. and {Leung}, S.~C. and {Nomoto}, K. and {Madau}, P. and {Hirschi}, R. and {Kaiser}, E. and {Jones}, S. and {Mondal}, S. and {Chruslinska}, M. and {Drozda}, P. and {Gerosa}, D. and {Doctor}, Z. and {Giersz}, M. and {Ekstrom}, S. and {Georgy}, C. and {Askar}, A. and {Baibhav}, V. and {Wysocki}, D. and {Natan}, T. and {Farr}, W.~M. and {Wiktorowicz}, G. and {Coleman Miller}, M. and {Farr}, B. and {Lasota}, J. -P.},
        title = "{Evolutionary roads leading to low effective spins, high black hole masses, and O1/O2 rates for LIGO/Virgo binary black holes}",
      journal = {\aap},
         year = 2020,
        month = apr,
       volume = {636},
          eid = {A104},
        pages = {A104},
          doi = {10.1051/0004-6361/201936528},
archivePrefix = {arXiv},
       eprint = {1706.07053},
 primaryClass = {astro-ph.HE},
       adsurl = {https://ui.adsabs.harvard.edu/abs/2020A&A...636A.104B}
}

@ARTICLE{Hobbs2005,
	author = {{Hobbs}, G. and {Lorimer}, D.~R. and {Lyne}, A.~G. and {Kramer}, M.
	},
	title = "{A statistical study of 233 pulsar proper motions}",
	journal = {\mnras},
	year = 2005,
	month = jul,
	volume = 360,
	pages = {974-992},
	doi = {10.1111/j.1365-2966.2005.09087.x}
}

@ARTICLE{Sana1207,
   author = {{Sana}, H. and {de Mink}, S.~E. and {de Koter}, A. and {Langer}, N. and 
	{Evans}, C.~J. and {Gieles}, M. and {Gosset}, E. and {Izzard}, R.~G. and 
	{Le Bouquin}, J.-B. and {Schneider}, F.~R.~N.},
    title = "{Binary Interaction Dominates the Evolution of Massive Stars}",
  journal = {Science},
archivePrefix = "arXiv",
   eprint = {1207.6397},
 primaryClass = "astro-ph.SR",
     year = 2012,
    month = jul,
   volume = 337,
    pages = {444-},
      doi = {10.1126/science.1223344},
   adsurl = {http://adsabs.harvard.edu/abs/2012Sci...337..444S}
}

@ARTICLE{Belczynski2008,
   author = {{Belczynski}, K. and {Kalogera}, V. and {Rasio}, F.~A. and {Taam}, R.~E. and 
	{Zezas}, A. and {Bulik}, T. and {Maccarone}, T.~J. and {Ivanova}, N.
	},
    title = "{Compact Object Modeling with the StarTrack Population Synthesis Code}",
  journal = {\apjs},
   eprint = {astro-ph/0511811},
     year = 2008,
    month = jan,
   volume = 174,
    pages = {223-260},
      doi = {10.1086/521026},
   adsurl = {https://ui.adsabs.harvard.edu/abs/2008ApJS..174..223B}
}

@ARTICLE{2015ApJ...814...58D,
   author = {{de Mink}, S.~E. and {Belczynski}, K.},
    title = "{Merger Rates of Double Neutron Stars and Stellar Origin Black Holes: The Impact of Initial Conditions on Binary Evolution Predictions}",
  journal = {\apj},
archivePrefix = "arXiv",
   eprint = {1506.03573},
 primaryClass = "astro-ph.HE",
     year = 2015,
    month = nov,
   volume = 814,
      eid = {58},
    pages = {58},
      doi = {10.1088/0004-637X/814/1/58},
   adsurl = {https://ui.adsabs.harvard.edu/abs/2015ApJ...814...58D}
}

@ARTICLE{2002Sci...295...82K,
       author = {{Kroupa}, Pavel},
        title = "{The Initial Mass Function of Stars: Evidence for Uniformity in Variable Systems}",
      journal = {Science},
         year = "2002",
        month = "Jan",
       volume = {295},
       number = {5552},
        pages = {82-91},
          doi = {10.1126/science.1067524},
archivePrefix = {arXiv},
       eprint = {astro-ph/0201098},
 primaryClass = {astro-ph},
       adsurl = {https://ui.adsabs.harvard.edu/abs/2002Sci...295...82K}
}

@ARTICLE{Olejak2020,
       author = {{Olejak}, A. and {Belczynski}, K. and {Bulik}, T. and {Sobolewska}, M.},
        title = "{Synthetic catalog of black holes in the Milky Way}",
      journal = {\aap},
         year = 2020,
        month = jun,
       volume = {638},
          eid = {A94},
        pages = {A94},
          doi = {10.1051/0004-6361/201936557},
archivePrefix = {arXiv},
       eprint = {1908.08775},
 primaryClass = {astro-ph.SR},
       adsurl = {https://ui.adsabs.harvard.edu/abs/2020A&A...638A..94O}
}

@ARTICLE{Fryer2022,
       author = {{Fryer}, Chris L. and {Olejak}, Aleksandra and {Belczynski}, Krzysztof},
        title = "{The Effect of Supernova Convection On Neutron Star and Black Hole Masses}",
      journal = {\apj},
         year = 2022,
        month = jun,
       volume = {931},
       number = {2},
          eid = {94},
        pages = {94},
          doi = {10.3847/1538-4357/ac6ac9},
archivePrefix = {arXiv},
       eprint = {2204.13025},
 primaryClass = {astro-ph.HE},
       adsurl = {https://ui.adsabs.harvard.edu/abs/2022ApJ...931...94F}
}

@ARTICLE{Olejak2022,
       author = {{Olejak}, Aleksandra and {Fryer}, Chris L. and {Belczynski}, Krzysztof and {Baibhav}, Vishal},
        title = "{The role of supernova convection for the lower mass gap in the isolated binary formation of gravitational wave sources}",
      journal = {\mnras},
         year = 2022,
        month = oct,
       volume = {516},
       number = {2},
        pages = {2252-2271},
          doi = {10.1093/mnras/stac2359},
archivePrefix = {arXiv},
       eprint = {2204.09061},
 primaryClass = {astro-ph.HE},
       adsurl = {https://ui.adsabs.harvard.edu/abs/2022MNRAS.516.2252O}
}

@ARTICLE{Patton2020,
       author = {{Patton}, Rachel A. and {Sukhbold}, Tuguldur},
        title = "{Towards a realistic explosion landscape for binary population synthesis}",
      journal = {\mnras},
         year = 2020,
        month = dec,
       volume = {499},
       number = {2},
        pages = {2803-2816},
          doi = {10.1093/mnras/staa3029},
archivePrefix = {arXiv},
       eprint = {2005.03055},
 primaryClass = {astro-ph.SR},
       adsurl = {https://ui.adsabs.harvard.edu/abs/2020MNRAS.499.2803P}
}

@article{Schneider2021,
	author = {{Schneider, F. R. N.} and {Podsiadlowski, Ph.} and {M\"uller, B.}},
	title = {Pre-supernova evolution, compact-object masses, and explosion properties of stripped binary stars},
	DOI= "10.1051/0004-6361/202039219",
	url= "https://doi.org/10.1051/0004-6361/202039219",
	journal = {A\&A},
	year = 2021,
	volume = 645,
	pages = "A5",
}

@ARTICLE{Janka2024,
       author = {{Janka}, H. -Thomas and {Kresse}, Daniel},
        title = "{Interplay Between Neutrino Kicks and Hydrodynamic Kicks of Neutron Stars and Black Holes}",
      journal = {arXiv e-prints},
         year = 2024,
        month = jan,
          eid = {arXiv:2401.13817},
        pages = {arXiv:2401.13817},
          doi = {10.48550/arXiv.2401.13817},
archivePrefix = {arXiv},
       eprint = {2401.13817},
 primaryClass = {astro-ph.HE},
       adsurl = {https://ui.adsabs.harvard.edu/abs/2024arXiv240113817J}
}

@ARTICLE{Cesares2014,
       author = {{Casares}, J. and {Jonker}, P.~G.},
        title = "{Mass Measurements of Stellar and Intermediate-Mass Black Holes}",
      journal = {\ssr},
         year = 2014,
        month = sep,
       volume = {183},
       number = {1-4},
        pages = {223-252},
          doi = {10.1007/s11214-013-0030-6},
archivePrefix = {arXiv},
       eprint = {1311.5118},
 primaryClass = {astro-ph.HE},
       adsurl = {https://ui.adsabs.harvard.edu/abs/2014SSRv..183..223C}
}

@ARTICLE{Xu2026,
       author = {{Xu}, Xiao-Tian and {Podsiadlowski}, Philipp and {Langer}, Norbert and {Wang}, Xue-Feng and {Li}, Xiang-Dong and {Heger}, Alexander and {Mackey}, Jonathan and {Gr{\"a}fener}, G{\"o}tz and {Jin}, Harim},
        title = "{Evolution of wide O star binaries through their LBV stage. Population synthesis with mass-ejection-driven orbital evolution}",
      journal = {arXiv e-prints},
         year = 2026,
        month = mar,
          eid = {arXiv:2603.14840},
        pages = {arXiv:2603.14840},
          doi = {10.48550/arXiv.2603.14840},
archivePrefix = {arXiv},
       eprint = {2603.14840},
 primaryClass = {astro-ph.SR},
       adsurl = {https://ui.adsabs.harvard.edu/abs/2026arXiv260314840X}
}

@ARTICLE{Zdziarski2026,
       author = {{Zdziarski}, Andrzej A. and {Marcel}, Gr{\'e}goire and {Veledina}, Alexandra and {Olejak}, Aleksandra and {Lan{\v{c}}ov{\'a}}, Debora},
        title = "{Spins of black holes in X-ray binaries and the tension with the gravitational wave measurements}",
      journal = {\nar},
         year = 2026,
        month = jun,
       volume = {102},
          eid = {101746},
        pages = {101746},
          doi = {10.1016/j.newar.2025.101746},
archivePrefix = {arXiv},
       eprint = {2506.00623},
 primaryClass = {astro-ph.HE},
       adsurl = {https://ui.adsabs.harvard.edu/abs/2026NewAR.10201746Z}
}

@ARTICLE{Olejak2026,
       author = {{Olejak}, Aleksandra and {Klencki}, Jakub and {Gomez}, Alejandro Vigna- and {de Mink}, Selma E. and {van Son}, Lieke and {Cehula}, Jakub and {Stegmann}, Jakob and {Ryu}, Taeho and {Hendriks}, David D.},
        title = "{Nonconservative Mass Transfer as a Formation Channel for Gaia Black Hole Systems}",
      journal = {\apj},
         year = 2026,
        month = jul,
       volume = {1006},
       number = {1},
          eid = {13},
        pages = {13},
          doi = {10.3847/1538-4357/ae8097},
archivePrefix = {arXiv},
       eprint = {2511.10728},
 primaryClass = {astro-ph.HE},
       adsurl = {https://ui.adsabs.harvard.edu/abs/2026ApJ..1006...13O}
}

@ARTICLE{LVKproprties2026,
       author = {{The LIGO Scientific Collaboration} and {the Virgo Collaboration} and {the KAGRA Collaboration} and {Abac}, A.~G. and {Abe}, A. and {Abouelfettouh}, I. and {Acernese}, F. and {Ackley}, K. and {Adam}, A. and {Adhicary}, S. and {Adhikari}, D. and {Adhikari}, R.~X. and {Adkins}, V.~K. and {Afroz}, S. and {Agapito}, A. and {Agarwal}, D. and {Agathos}, M. and {Aggarwal}, N. and {Aggarwal}, S. and {Aguiar}, O.~D. and {Ahrend}, I.-L. and {Aiello}, L. and {Ain}, A. and {Ajith}, P. and {Akutsu}, T. and {Albers}, L. and {Ali}, W. and {Al-Kershi}, S. and {Allene}, C. and {Allocca}, A. and {Al-Shammari}, S. and {Alvarez}, J.~A. and {Alvarez-Lopez}, S. and {Amar}, W. and {Amarasinghe}, O. and {Amato}, A. and {Amicucci}, F. and {Amra}, C. and {Anand}, A.~B. and {Anand}, C. and {Ananyeva}, A. and {Anderson}, S.~B. and {Anderson}, W.~G. and {Andia}, M. and {Ando}, M. and {Andrade-Oliveira}, F. and {Andr{\'e}s-Carcasona}, M. and {Andrey}, J.~L. and {Andri{\'c}}, T. and {Anglin}, J. and {Anna}, J. and {Antelis}, J.~M. and {Antier}, S. and {Antonini}, F. and {Aoki}, T. and {Aoumi}, M. and {Appavuravther}, E.~Z. and {Appelt}, E.~A. and {Appert}, S. and {Apple}, S.~K. and {Arai}, K. and {Araya}, A. and {Araya}, M.~C. and {Arca Sedda}, M. and {Arciprete}, F. and {Areeda}, J.~S. and {Aritomi}, N. and {Armato}, F. and {Armstrong}, S. and {Arnaud}, N. and {Arogeti}, M. and {Aronson}, S.~M. and {Ashton}, G. and {Aso}, Y. and {Asprea}, L. and {Assiduo}, M. and {Assis de Souza Melo}, S. and {Aston}, S.~M. and {Astone}, P. and {Aswathi}, P.~S. and {Attadio}, F. and {Aubin}, F. and {AultONeal}, K. and {Avallone}, G. and {Avdeev}, N. and {Avila}, E.~A. and {Babak}, S. and {Badger}, C. and {Bae}, S. and {Bagnasco}, S. and {Baimukhametova}, S. and {Baiotti}, L. and {Baka}, T. and {Baker}, K.~A. and {Baker}, T. and {Balbi}, G. and {Baldi}, G. and {Baldicchi}, N. and {Ball}, M. and {Ballardin}, G. and {Ballelli}, M. and {Ballmer}, S.~W. and {Banagiri}, S. and {Banerjee}, B. and {Bankar}, D. and {Baptiste}, T.~M. and {Baral}, P. and {Baratti}, M. and {Barayoga}, J.~C. and {Baric}, K. and {Barish}, B.~C. and {Barker}, D. and {Barman}, N. and {Barone}, F. and {Barr}, B. and {Barrios}, M. and {Barsotti}, L. and {Barsuglia}, M. and {Barta}, D. and {Barton}, M.~A. and {Bartos}, I. and {Basalaev}, A. and {Bassiri}, R. and {Basti}, A. and {Bawaj}, M. and {Bayley}, J.~C. and {Baylor}, A.~C. and {Baynard}, II, P.~A. and {Bazzan}, M. and {Bedakihale}, V.~M. and {Beirnaert}, F. and {Bejger}, M. and {Bell}, A.~S. and {Bellani}, C. and {Bellie}, D.~S. and {Beltran-Martinez}, D. and {Benedetti}, E. and {Benoit}, W. and {Bentara}, I. and {Ben Yaala}, M. and {Bera}, S. and {Bergamin}, F. and {Berger}, B.~K. and {Beroiz}, M. and {Berry}, C.~P.~L. and {Berry}, I. and {Bersanetti}, D. and {Bertheas}, T. and {Bertolini}, A. and {Betzwieser}, J. and {Beveridge}, D. and {Bevins}, N. and {Bezerra-Sobrinho}, J. and {Bhandare}, R. and {Bhatt}, R. and {Bhattacharjee}, A. and {Bhattacharjee}, D. and {Bhattacharyya}, S. and {Bhaumik}, S. and {Biancalana}, V. and {Bianchi}, F. and {Bilenko}, I.~A. and {Bilicki}, M. and {Billingsley}, G. and {Binetti}, A. and {Bini}, S. and {Biot}, S. and {Birnholtz}, O. and {Biscoveanu}, S. and {Bisht}, A. and {Bitossi}, M. and {Bizouard}, M.-A. and {Blaber}, S. and {Blackburn}, J.~K. and {Blagg}, L.~A. and {Blair}, C.~D. and {Blair}, D.~G. and {Bloch}, M. and {Bode}, N. and {Boettner}, N. and {Bogdan}, P. and {Boileau}, G. and {Boldrini}, M. and {Bolingbroke}, G.~N. and {Bonavena}, L.~D. and {Bonhomme}, V.~A. and {Bonilla}, E. and {Bonilla}, M.~S. and {Bonino}, A. and {Bonnand}, R. and {Borchers}, A. and {Borghi}, N. and {Boschi}, V. and {Bose}, S. and {Bossilkov}, V. and {Bothra}, Y. and {Boudon}, A. and {Boybeyi}, T.~D. and {Boyle}, M. and {Bozzi}, A.},
        title = "{GWTC-5.0: Population Properties of Merging Compact Binaries}",
      journal = {arXiv e-prints},
         year = 2026,
        month = may,
          eid = {arXiv:2605.27226},
        pages = {arXiv:2605.27226},
          doi = {10.48550/arXiv.2605.27226},
archivePrefix = {arXiv},
       eprint = {2605.27226},
 primaryClass = {astro-ph.HE},
       adsurl = {https://ui.adsabs.harvard.edu/abs/2026arXiv260527226T}
}

@ARTICLE{LVKcatlog2026,
       author = {{The LIGO Scientific Collaboration} and {the Virgo Collaboration} and {the KAGRA Collaboration} and {Abac}, A.~G. and {Abe}, A. and {Abouelfettouh}, I. and {Acernese}, F. and {Ackley}, K. and {Adam}, A. and {Adhicary}, S. and {Adhikari}, D. and {Adhikari}, R.~X. and {Adkins}, V.~K. and {Afroz}, S. and {Agapito}, A. and {Agarwal}, D. and {Agathos}, M. and {Aggarwal}, N. and {Aggarwal}, S. and {Aguiar}, O.~D. and {Ahrend}, I.-L. and {Aiello}, L. and {Ain}, A. and {Ajith}, P. and {Akutsu}, T. and {Albers}, L. and {Ali}, W. and {Al-Kershi}, S. and {Allene}, C. and {Allocca}, A. and {Al-Shammari}, S. and {Alvarez}, J.~A. and {Alvarez-Lopez}, S. and {Amar}, W. and {Amarasinghe}, O. and {Amato}, A. and {Amicucci}, F. and {Amra}, C. and {Anand}, A.~B. and {Anand}, C. and {Ananyeva}, A. and {Anderson}, S.~B. and {Anderson}, W.~G. and {Andia}, M. and {Ando}, M. and {Andrade-Oliveira}, F. and {Andr{\'e}s-Carcasona}, M. and {Andrey}, J.~L. and {Andri{\'c}}, T. and {Anglin}, J. and {Anna}, J. and {Antelis}, J.~M. and {Antier}, S. and {Aoki}, T. and {Aoumi}, M. and {Appavuravther}, E.~Z. and {Appelt}, E.~A. and {Appert}, S. and {Apple}, S.~K. and {Arai}, K. and {Araya}, A. and {Araya}, M.~C. and {Arca Sedda}, M. and {Arciprete}, F. and {Areeda}, J.~S. and {Aritomi}, N. and {Armato}, F. and {Armstrong}, S. and {Arnaud}, N. and {Arogeti}, M. and {Aronson}, S.~M. and {Ashton}, G. and {Aso}, Y. and {Asprea}, L. and {Assiduo}, M. and {Assis de Souza Melo}, S. and {Aston}, S.~M. and {Astone}, P. and {Aswathi}, P.~S. and {Attadio}, F. and {Aubin}, F. and {AultONeal}, K. and {Avallone}, G. and {Avdeev}, N. and {Avila}, E.~A. and {Babak}, S. and {Badger}, C. and {Bae}, S. and {Bagnasco}, S. and {Baimukhametova}, S. and {Baiotti}, L. and {Baka}, T. and {Baker}, K.~A. and {Baker}, T. and {Balbi}, G. and {Baldi}, G. and {Baldicchi}, N. and {Ball}, M. and {Ballardin}, G. and {Ballelli}, M. and {Ballmer}, S.~W. and {Banagiri}, S. and {Banerjee}, B. and {Bankar}, D. and {Baptiste}, T.~M. and {Baral}, P. and {Baratti}, M. and {Barayoga}, J.~C. and {Baric}, K. and {Barish}, B.~C. and {Barker}, D. and {Barman}, N. and {Barone}, F. and {Barr}, B. and {Barrios}, M. and {Barsotti}, L. and {Barsuglia}, M. and {Barta}, D. and {Barton}, M.~A. and {Bartos}, I. and {Basalaev}, A. and {Bassiri}, R. and {Basti}, A. and {Bawaj}, M. and {Bayley}, J.~C. and {Baylor}, A.~C. and {Baynard}, II, P.~A. and {Bazzan}, M. and {Bedakihale}, V.~M. and {Beirnaert}, F. and {Bejger}, M. and {Bell}, A.~S. and {Bellani}, C. and {Bellie}, D.~S. and {Beltran-Martinez}, D. and {Benedetti}, E. and {Benoit}, W. and {Bentara}, I. and {Ben Yaala}, M. and {Bera}, S. and {Bergamin}, F. and {Berger}, B.~K. and {Beroiz}, M. and {Berry}, C.~P.~L. and {Berry}, I. and {Bersanetti}, D. and {Bertheas}, T. and {Bertolini}, A. and {Betzwieser}, J. and {Beveridge}, D. and {Bevins}, N. and {Bezerra-Sobrinho}, J. and {Bhandare}, R. and {Bhatt}, R. and {Bhattacharjee}, A. and {Bhattacharjee}, D. and {Bhattacharyya}, S. and {Bhaumik}, S. and {Biancalana}, V. and {Bianchi}, F. and {Bilenko}, I.~A. and {Bilicki}, M. and {Billingsley}, G. and {Binetti}, A. and {Bini}, S. and {Biot}, S. and {Birnholtz}, O. and {Biscoveanu}, S. and {Bisht}, A. and {Bitossi}, M. and {Bizouard}, M.-A. and {Blaber}, S. and {Blackburn}, J.~K. and {Blagg}, L.~A. and {Blair}, C.~D. and {Blair}, D.~G. and {Bloch}, M. and {Bode}, N. and {Boettner}, N. and {Bogdan}, P. and {Boileau}, G. and {Boldrini}, M. and {Bolingbroke}, G.~N. and {Bonavena}, L.~D. and {Bonhomme}, V.~A. and {Bonilla}, E. and {Bonilla}, M.~S. and {Bonino}, A. and {Bonnand}, R. and {Borchers}, A. and {Borghi}, N. and {Boschi}, V. and {Bose}, S. and {Bossilkov}, V. and {Bothra}, Y. and {Boudon}, A. and {Boybeyi}, T.~D. and {Boyle}, M. and {Bozzi}, A. and {Bradaschia}, C.},
        title = "{GWTC-5.0: Observations from the Second Part of the Fourth LIGO-Virgo-KAGRA Observing Run and Updates to the Gravitational-Wave Transient Catalog}",
      journal = {arXiv e-prints},
         year = 2026,
        month = may,
          eid = {arXiv:2605.27225},
        pages = {arXiv:2605.27225},
          doi = {10.48550/arXiv.2605.27225},
archivePrefix = {arXiv},
       eprint = {2605.27225},
 primaryClass = {gr-qc},
       adsurl = {https://ui.adsabs.harvard.edu/abs/2026arXiv260527225T}
}

@ARTICLE{StegmannOlejak2026,
       author = {{Stegmann}, Jakob and {Olejak}, Aleksandra},
        title = "{Mass and spin properties of black-hole mergers reveal formation in triples}",
      journal = {arXiv e-prints},
         year = 2026,
        month = sep,
          eid = {arXiv:2609.30378},
        pages = {arXiv:2609.30378},
          doi = {10.48550/arXiv.2609.30378},
archivePrefix = {arXiv},
       eprint = {2609.30378},
 primaryClass = {astro-ph.HE},
       adsurl = {https://ui.adsabs.harvard.edu/abs/2026arXiv260930378S}
}

@ARTICLE{Hunter2007,
       author = {{Hunter}, John D.},
        title = "{Matplotlib: A 2D Graphics Environment}",
      journal = {Computing in Science and Engineering},
         year = 2007,
        month = jan,
       volume = {9},
       number = {3},
        pages = {90-95},
          doi = {10.1109/MCSE.2007.55},
       adsurl = {https://ui.adsabs.harvard.edu/abs/2007CSE.....9...90H}
}

@article{Moe_2017,
   title={Mind Your Ps and Qs: The Interrelation between Period (P) and Mass-ratio (Q) Distributions of Binary Stars},
   volume={230},
   ISSN={1538-4365},
   url={http://dx.doi.org/10.3847/1538-4365/aa6fb6},
   DOI={10.3847/1538-4365/aa6fb6},
   number={2},
   journal={The Astrophysical Journal Supplement Series},
   publisher={American Astronomical Society},
   author={Moe, Maxwell and Di Stefano, Rosanne},
   year={2017},
   month="June", pages={15} }

@ARTICLE{OlejakStegmann2026,
       author = {{Olejak}, Aleksandra and {Stegmann}, Jakob},
        title = "{Binary Evolution Can Mimic the Pair-Instability Mass Gap in Black Hole Mergers}",
      journal = {arXiv e-prints},
         year = 2026,
        month = apr,
          eid = {arXiv:2604.18676},
        pages = {arXiv:2604.18676},
          doi = {10.48550/arXiv.2604.18676},
archivePrefix = {arXiv},
       eprint = {2604.18676},
 primaryClass = {astro-ph.HE},
       adsurl = {https://ui.adsabs.harvard.edu/abs/2026arXiv260418676O}
}

@ARTICLE{Wagg2026,
       author = {{Wagg}, Tom and {Breivik}, Katelyn and {Price-Whelan}, Adrian M. and {Renzo}, Mathieu and {Dalcanton}, Julianne J. and {Abrams}, Natasha S.},
        title = "{Charting the Galactic Underworld I: Comprehensive simulations of the kinematics, rates, and demographics of Milky Way black holes}",
      journal = {arXiv e-prints},
         year = 2026,
        month = jul,
          eid = {arXiv:2607.22814},
        pages = {arXiv:2607.22814},
          doi = {10.48550/arXiv.2607.22814},
archivePrefix = {arXiv},
       eprint = {2607.22814},
 primaryClass = {astro-ph.GA},
       adsurl = {https://scixplorer.org/abs/2026arXiv260722814W}
}

@ARTICLE{Rocha2026,
       author = {{Rocha}, L{\'\i}via S. and {Pires}, Nathalia and {de S{\'a}}, Lucas M. and {Martins}, Bianca B. and {Bar{\~a}o}, Lucas G. and {Sampaio}, Guilherme R.~C. and {Rodrigues}, Davi V. and {Takahashi}, Rachel M.~G. and {de Avellar}, M.~G.~B. and {Horvath}, J.~E. and et al.},
        title = "{The Galactic Black Hole Mass Distribution}",
      journal = {\apjs},
         year = 2026,
        month = nov,
       volume = {287},
       number = {1},
          eid = {20},
        pages = {20},
          doi = {10.3847/1538-4365/aea6ab},
archivePrefix = {arXiv},
       eprint = {2609.14154},
 primaryClass = {astro-ph.HE},
       adsurl = {https://scixplorer.org/abs/2026ApJS..287...20R}
}

@ARTICLE{Kiato2026,
       author = {{Kiato}, Ilia and {Lipschultz}, Pierson and {Kalogera}, Vicky and {Andrews}, Jeff J. and {Briel}, Max M. and {Chattaraj}, Abhishek and {Gossage}, Seth and {Srivastava}, Philipp M.},
        title = "{Uncovering the Physical Origins of Black Holes in the Milky Way for Astronomical Surveys}",
      journal = {arXiv e-prints},
         year = 2026,
        month = oct,
          eid = {arXiv:2610.07152},
        pages = {arXiv:2610.07152},
          doi = {10.48550/arXiv.2610.07152},
archivePrefix = {arXiv},
       eprint = {2610.07152},
 primaryClass = {astro-ph.HE},
       adsurl = {https://scixplorer.org/abs/2026arXiv261007152K}
}

@article{VignaGomezRamirezRuiz2023,
       author = {{Vigna-G{\'o}mez}, Alejandro and {Ramirez-Ruiz}, Enrico},
        title = "{A Binary Origin for the First Isolated Stellar-mass Black Hole Detected with Astrometric Microlensing}",
      journal = {\apjl},
         year = 2023,
        month = mar,
       volume = {946},
       number = {1},
          eid = {L2},
        pages = {L2},
          doi = {10.3847/2041-8213/acc076},
archivePrefix = {arXiv},
       eprint = {2203.08478},
 primaryClass = {astro-ph.GA},
       adsurl = {https://scixplorer.org/abs/2023ApJ...946L...2V}
}

@ARTICLE{Mapelli2026,
       author = {{Mapelli}, Michela and {Sgalletta}, Cecilia and {M{\"u}ller-Horn}, Johanna and {Iorio}, Giuliano and {Rinaldi}, Stefano and {Burt}, Christian and {Mar{\'\i}n Pina}, Daniel and {Romagnolo}, Amedeo},
        title = "{The role of accretion efficiency, natal kicks, and angular momentum transport in the formation of the Gaia black holes}",
      journal = {arXiv e-prints},
         year = 2026,
        month = apr,
          eid = {arXiv:2604.12839},
        pages = {arXiv:2604.12839},
          doi = {10.48550/arXiv.2604.12839},
archivePrefix = {arXiv},
       eprint = {2604.12839},
 primaryClass = {astro-ph.HE},
       adsurl = {https://ui.adsabs.harvard.edu/abs/2026arXiv260412839M}
}

@ARTICLE{Chawla2025,
       author = {{Chawla}, Chirag and {Chatterjee}, Sourav and {Breivik}, Katelyn},
        title = "{Gaia's promise to detect compact-object binaries: where we stand with the third data release}",
      journal = {arXiv e-prints},
         year = 2025,
        month = aug,
          eid = {arXiv:2508.21805},
        pages = {arXiv:2508.21805},
          doi = {10.48550/arXiv.2508.21805},
archivePrefix = {arXiv},
       eprint = {2508.21805},
 primaryClass = {astro-ph.SR},
       adsurl = {https://ui.adsabs.harvard.edu/abs/2025arXiv250821805C}
}

@ARTICLE{GAIA2016,
       author = {{Gaia Collaboration} and {Prusti}, T. and {de Bruijne}, J.~H.~J. and {Brown}, A.~G.~A. and {Vallenari}, A. and {Babusiaux}, C. and {Bailer-Jones}, C.~A.~L. and {Bastian}, U. and {Biermann}, M. and {Evans}, D.~W. and {Eyer}, L. and {Jansen}, F. and {Jordi}, C. and {Klioner}, S.~A. and {Lammers}, U. and {Lindegren}, L. and {Luri}, X. and {Mignard}, F. and {Milligan}, D.~J. and {Panem}, C. and {Poinsignon}, V. and {Pourbaix}, D. and {Randich}, S. and {Sarri}, G. and {Sartoretti}, P. and {Siddiqui}, H.~I. and {Soubiran}, C. and {Valette}, V. and {van Leeuwen}, F. and {Walton}, N.~A. and {Aerts}, C. and {Arenou}, F. and {Cropper}, M. and {Drimmel}, R. and {H{\o}g}, E. and {Katz}, D. and {Lattanzi}, M.~G. and {O'Mullane}, W. and {Grebel}, E.~K. and {Holland}, A.~D. and {Huc}, C. and {Passot}, X. and {Bramante}, L. and {Cacciari}, C. and {Casta{\~n}eda}, J. and {Chaoul}, L. and {Cheek}, N. and {De Angeli}, F. and {Fabricius}, C. and {Guerra}, R. and {Hern{\'a}ndez}, J. and {Jean-Antoine-Piccolo}, A. and {Masana}, E. and {Messineo}, R. and {Mowlavi}, N. and {Nienartowicz}, K. and {Ord{\'o}{\~n}ez-Blanco}, D. and {Panuzzo}, P. and {Portell}, J. and {Richards}, P.~J. and {Riello}, M. and {Seabroke}, G.~M. and {Tanga}, P. and {Th{\'e}venin}, F. and {Torra}, J. and {Els}, S.~G. and {Gracia-Abril}, G. and {Comoretto}, G. and {Garcia-Reinaldos}, M. and {Lock}, T. and {Mercier}, E. and {Altmann}, M. and {Andrae}, R. and {Astraatmadja}, T.~L. and {Bellas-Velidis}, I. and {Benson}, K. and {Berthier}, J. and {Blomme}, R. and {Busso}, G. and {Carry}, B. and {Cellino}, A. and {Clementini}, G. and {Cowell}, S. and {Creevey}, O. and {Cuypers}, J. and {Davidson}, M. and {De Ridder}, J. and {de Torres}, A. and {Delchambre}, L. and {Dell'Oro}, A. and {Ducourant}, C. and {Fr{\'e}mat}, Y. and {Garc{\'\i}a-Torres}, M. and {Gosset}, E. and {Halbwachs}, J. -L. and {Hambly}, N.~C. and {Harrison}, D.~L. and {Hauser}, M. and {Hestroffer}, D. and {Hodgkin}, S.~T. and {Huckle}, H.~E. and {Hutton}, A. and {Jasniewicz}, G. and {Jordan}, S. and {Kontizas}, M. and {Korn}, A.~J. and {Lanzafame}, A.~C. and {Manteiga}, M. and {Moitinho}, A. and {Muinonen}, K. and {Osinde}, J. and {Pancino}, E. and {Pauwels}, T. and {Petit}, J. -M. and {Recio-Blanco}, A. and {Robin}, A.~C. and {Sarro}, L.~M. and {Siopis}, C. and {Smith}, M. and {Smith}, K.~W. and {Sozzetti}, A. and {Thuillot}, W. and {van Reeven}, W. and {Viala}, Y. and {Abbas}, U. and {Abreu Aramburu}, A. and {Accart}, S. and {Aguado}, J.~J. and {Allan}, P.~M. and {Allasia}, W. and {Altavilla}, G. and {{\'A}lvarez}, M.~A. and {Alves}, J. and {Anderson}, R.~I. and {Andrei}, A.~H. and {Anglada Varela}, E. and {Antiche}, E. and {Antoja}, T. and {Ant{\'o}n}, S. and {Arcay}, B. and {Atzei}, A. and {Ayache}, L. and {Bach}, N. and {Baker}, S.~G. and {Balaguer-N{\'u}{\~n}ez}, L. and {Barache}, C. and {Barata}, C. and {Barbier}, A. and {Barblan}, F. and {Baroni}, M. and {Barrado y Navascu{\'e}s}, D. and {Barros}, M. and {Barstow}, M.~A. and {Becciani}, U. and {Bellazzini}, M. and {Bellei}, G. and {Bello Garc{\'\i}a}, A. and {Belokurov}, V. and {Bendjoya}, P. and {Berihuete}, A. and {Bianchi}, L. and {Bienaym{\'e}}, O. and {Billebaud}, F. and {Blagorodnova}, N. and {Blanco-Cuaresma}, S. and {Boch}, T. and {Bombrun}, A. and {Borrachero}, R. and {Bouquillon}, S. and {Bourda}, G. and {Bouy}, H. and {Bragaglia}, A. and {Breddels}, M.~A. and {Brouillet}, N. and {Br{\"u}semeister}, T. and {Bucciarelli}, B. and {Budnik}, F. and {Burgess}, P. and {Burgon}, R. and {Burlacu}, A. and {Busonero}, D. and {Buzzi}, R. and {Caffau}, E. and {Cambras}, J. and {Campbell}, H. and {Cancelliere}, R. and {Cantat-Gaudin}, T. and {Carlucci}, T. and {Carrasco}, J.~M. and {Castellani}, M. and {Charlot}, P. and {Charnas}, J. and {Charvet}, P. and {Chassat}, F. and {Chiavassa}, A. and {Clotet}, M. and {Cocozza}, G. and {Collins}, R.~S. and {Collins}, P. and {Costigan}, G.},
        title = "{The Gaia mission}",
      journal = {\aap},
         year = 2016,
        month = nov,
       volume = {595},
          eid = {A1},
        pages = {A1},
          doi = {10.1051/0004-6361/201629272},
archivePrefix = {arXiv},
       eprint = {1609.04153},
 primaryClass = {astro-ph.IM},
       adsurl = {https://ui.adsabs.harvard.edu/abs/2016A&A...595A...1G}
}

@ARTICLE{GAIA2018,
       author = {{Gaia Collaboration} and {Brown}, A.~G.~A. and {Vallenari}, A. and {Prusti}, T. and {de Bruijne}, J.~H.~J. and {Babusiaux}, C. and {Bailer-Jones}, C.~A.~L. and {Biermann}, M. and {Evans}, D.~W. and {Eyer}, L. and {Jansen}, F. and {Jordi}, C. and {Klioner}, S.~A. and {Lammers}, U. and {Lindegren}, L. and {Luri}, X. and {Mignard}, F. and {Panem}, C. and {Pourbaix}, D. and {Randich}, S. and {Sartoretti}, P. and {Siddiqui}, H.~I. and {Soubiran}, C. and {van Leeuwen}, F. and {Walton}, N.~A. and {Arenou}, F. and {Bastian}, U. and {Cropper}, M. and {Drimmel}, R. and {Katz}, D. and {Lattanzi}, M.~G. and {Bakker}, J. and {Cacciari}, C. and {Casta{\~n}eda}, J. and {Chaoul}, L. and {Cheek}, N. and {De Angeli}, F. and {Fabricius}, C. and {Guerra}, R. and {Holl}, B. and {Masana}, E. and {Messineo}, R. and {Mowlavi}, N. and {Nienartowicz}, K. and {Panuzzo}, P. and {Portell}, J. and {Riello}, M. and {Seabroke}, G.~M. and {Tanga}, P. and {Th{\'e}venin}, F. and {Gracia-Abril}, G. and {Comoretto}, G. and {Garcia-Reinaldos}, M. and {Teyssier}, D. and {Altmann}, M. and {Andrae}, R. and {Audard}, M. and {Bellas-Velidis}, I. and {Benson}, K. and {Berthier}, J. and {Blomme}, R. and {Burgess}, P. and {Busso}, G. and {Carry}, B. and {Cellino}, A. and {Clementini}, G. and {Clotet}, M. and {Creevey}, O. and {Davidson}, M. and {De Ridder}, J. and {Delchambre}, L. and {Dell'Oro}, A. and {Ducourant}, C. and {Fern{\'a}ndez-Hern{\'a}ndez}, J. and {Fouesneau}, M. and {Fr{\'e}mat}, Y. and {Galluccio}, L. and {Garc{\'\i}a-Torres}, M. and {Gonz{\'a}lez-N{\'u}{\~n}ez}, J. and {Gonz{\'a}lez-Vidal}, J.~J. and {Gosset}, E. and {Guy}, L.~P. and {Halbwachs}, J. -L. and {Hambly}, N.~C. and {Harrison}, D.~L. and {Hern{\'a}ndez}, J. and {Hestroffer}, D. and {Hodgkin}, S.~T. and {Hutton}, A. and {Jasniewicz}, G. and {Jean-Antoine-Piccolo}, A. and {Jordan}, S. and {Korn}, A.~J. and {Krone-Martins}, A. and {Lanzafame}, A.~C. and {Lebzelter}, T. and {L{\"o}ffler}, W. and {Manteiga}, M. and {Marrese}, P.~M. and {Mart{\'\i}n-Fleitas}, J.~M. and {Moitinho}, A. and {Mora}, A. and {Muinonen}, K. and {Osinde}, J. and {Pancino}, E. and {Pauwels}, T. and {Petit}, J. -M. and {Recio-Blanco}, A. and {Richards}, P.~J. and {Rimoldini}, L. and {Robin}, A.~C. and {Sarro}, L.~M. and {Siopis}, C. and {Smith}, M. and {Sozzetti}, A. and {S{\"u}veges}, M. and {Torra}, J. and {van Reeven}, W. and {Abbas}, U. and {Abreu Aramburu}, A. and {Accart}, S. and {Aerts}, C. and {Altavilla}, G. and {{\'A}lvarez}, M.~A. and {Alvarez}, R. and {Alves}, J. and {Anderson}, R.~I. and {Andrei}, A.~H. and {Anglada Varela}, E. and {Antiche}, E. and {Antoja}, T. and {Arcay}, B. and {Astraatmadja}, T.~L. and {Bach}, N. and {Baker}, S.~G. and {Balaguer-N{\'u}{\~n}ez}, L. and {Balm}, P. and {Barache}, C. and {Barata}, C. and {Barbato}, D. and {Barblan}, F. and {Barklem}, P.~S. and {Barrado}, D. and {Barros}, M. and {Barstow}, M.~A. and {Bartholom{\'e} Mu{\~n}oz}, S. and {Bassilana}, J. -L. and {Becciani}, U. and {Bellazzini}, M. and {Berihuete}, A. and {Bertone}, S. and {Bianchi}, L. and {Bienaym{\'e}}, O. and {Blanco-Cuaresma}, S. and {Boch}, T. and {Boeche}, C. and {Bombrun}, A. and {Borrachero}, R. and {Bossini}, D. and {Bouquillon}, S. and {Bourda}, G. and {Bragaglia}, A. and {Bramante}, L. and {Breddels}, M.~A. and {Bressan}, A. and {Brouillet}, N. and {Br{\"u}semeister}, T. and {Brugaletta}, E. and {Bucciarelli}, B. and {Burlacu}, A. and {Busonero}, D. and {Butkevich}, A.~G. and {Buzzi}, R. and {Caffau}, E. and {Cancelliere}, R. and {Cannizzaro}, G. and {Cantat-Gaudin}, T. and {Carballo}, R. and {Carlucci}, T. and {Carrasco}, J.~M. and {Casamiquela}, L. and {Castellani}, M. and {Castro-Ginard}, A. and {Charlot}, P. and {Chemin}, L. and {Chiavassa}, A. and {Cocozza}, G. and {Costigan}, G. and {Cowell}, S. and {Crifo}, F. and {Crosta}, M. and {Crowley}, C. and {Cuypers}, J. and {Dafonte}, C. and {Damerdji}, Y. and {Dapergolas}, A. and {David}, P. and {David}, M. and {de Laverny}, P. and {De Luise}, F.},
        title = "{Gaia Data Release 2. Summary of the contents and survey properties}",
      journal = {\aap},
         year = 2018,
        month = aug,
       volume = {616},
          eid = {A1},
        pages = {A1},
          doi = {10.1051/0004-6361/201833051},
archivePrefix = {arXiv},
       eprint = {1804.09365},
 primaryClass = {astro-ph.GA},
       adsurl = {https://ui.adsabs.harvard.edu/abs/2018A&A...616A...1G}
}

@ARTICLE{Sahu2022,
       author = {{Sahu}, Kailash C. and {Anderson}, Jay and {Casertano}, Stefano and {Bond}, Howard E. and {Udalski}, Andrzej and {Dominik}, Martin and {Calamida}, Annalisa and {Bellini}, Andrea and {Brown}, Thomas M. and {Rejkuba}, Marina and {Bajaj}, Varun and {Kains}, No{\'e} and {Ferguson}, Henry C. and {Fryer}, Chris L. and {Yock}, Philip and {Mr{\'o}z}, Przemek and {Koz{\l}owski}, Szymon and {Pietrukowicz}, Pawe{\l} and {Poleski}, Radek and {Skowron}, Jan and {Soszy{\'n}ski}, Igor and {Szyma{\'n}ski}, Micha{\l} K. and {Ulaczyk}, Krzysztof and {Wyrzykowski}, {\L}ukasz and {Barry}, Richard K. and {Bennett}, David P. and {Bond}, Ian A. and {Hirao}, Yuki and {Silva}, Stela Ishitani and {Kondo}, Iona and {Koshimoto}, Naoki and {Ranc}, Cl{\'e}ment and {Rattenbury}, Nicholas J. and {Sumi}, Takahiro and {Suzuki}, Daisuke and {Tristram}, Paul J. and {Vandorou}, Aikaterini and {Beaulieu}, Jean-Philippe and {Marquette}, Jean-Baptiste and {Cole}, Andrew and {Fouqu{\'e}}, Pascal and {Hill}, Kym and {Dieters}, Stefan and {Coutures}, Christian and {Dominis-Prester}, Dijana and {Bennett}, Clara and {Bachelet}, Etienne and {Menzies}, John and {Albrow}, Michael and {Pollard}, Karen and {Gould}, Andrew and {Yee}, Jennifer C. and {Allen}, William and {Almeida}, Leonardo A. and {Christie}, Grant and {Drummond}, John and {Gal-Yam}, Avishay and {Gorbikov}, Evgeny and {Jablonski}, Francisco and {Lee}, Chung-Uk and {Maoz}, Dan and {Manulis}, Ilan and {McCormick}, Jennie and {Natusch}, Tim and {Pogge}, Richard W. and {Shvartzvald}, Yossi and {J{\o}rgensen}, Uffe G. and {Alsubai}, Khalid A. and {Andersen}, Michael I. and {Bozza}, Valerio and {Novati}, Sebastiano Calchi and {Burgdorf}, Martin and {Hinse}, Tobias C. and {Hundertmark}, Markus and {Husser}, Tim-Oliver and {Kerins}, Eamonn and {Longa-Pe{\~n}a}, Penelope and {Mancini}, Luigi and {Penny}, Matthew and {Rahvar}, Sohrab and {Ricci}, Davide and {Sajadian}, Sedighe and {Skottfelt}, Jesper and {Snodgrass}, Colin and {Southworth}, John and {Tregloan-Reed}, Jeremy and {Wambsganss}, Joachim and {Wertz}, Olivier and {Tsapras}, Yiannis and {Street}, Rachel A. and {Bramich}, D.~M. and {Horne}, Keith and {Steele}, Iain A. and {RoboNet Collaboration}},
        title = "{An Isolated Stellar-mass Black Hole Detected through Astrometric Microlensing}",
      journal = {\apj},
         year = 2022,
        month = jul,
       volume = {933},
       number = {1},
          eid = {83},
        pages = {83},
          doi = {10.3847/1538-4357/ac739e},
archivePrefix = {arXiv},
       eprint = {2201.13296},
 primaryClass = {astro-ph.SR},
       adsurl = {https://ui.adsabs.harvard.edu/abs/2022ApJ...933...83S}
}

@ARTICLE{Lam2022,
       author = {{Lam}, Casey Y. and {Lu}, Jessica R. and {Udalski}, Andrzej and {Bond}, Ian and {Bennett}, David P. and {Skowron}, Jan and {Mr{\'o}z}, Przemek and {Poleski}, Radek and {Sumi}, Takahiro and {Szyma{\'n}ski}, Micha{\l} K. and {Koz{\l}owski}, Szymon and {Pietrukowicz}, Pawe{\l} and {Soszy{\'n}ski}, Igor and {Ulaczyk}, Krzysztof and {Wyrzykowski}, {\L}ukasz and {Miyazaki}, Shota and {Suzuki}, Daisuke and {Koshimoto}, Naoki and {Rattenbury}, Nicholas J. and {Hosek}, Matthew W. and {Abe}, Fumio and {Barry}, Richard and {Bhattacharya}, Aparna and {Fukui}, Akihiko and {Fujii}, Hirosane and {Hirao}, Yuki and {Itow}, Yoshitaka and {Kirikawa}, Rintaro and {Kondo}, Iona and {Matsubara}, Yutaka and {Matsumoto}, Sho and {Muraki}, Yasushi and {Olmschenk}, Greg and {Ranc}, Cl{\'e}ment and {Okamura}, Arisa and {Satoh}, Yuki and {Silva}, Stela Ishitani and {Toda}, Taiga and {Tristram}, Paul J. and {Vandorou}, Aikaterini and {Yama}, Hibiki and {Abrams}, Natasha S. and {Agarwal}, Shrihan and {Rose}, Sam and {Terry}, Sean K.},
        title = "{An Isolated Mass-gap Black Hole or Neutron Star Detected with Astrometric Microlensing}",
      journal = {\apjl},
         year = 2022,
        month = jul,
       volume = {933},
       number = {1},
          eid = {L23},
        pages = {L23},
          doi = {10.3847/2041-8213/ac7442},
archivePrefix = {arXiv},
       eprint = {2202.01903},
 primaryClass = {astro-ph.GA},
       adsurl = {https://ui.adsabs.harvard.edu/abs/2022ApJ...933L..23L}
}

@BOOK{Shapiro1983,
       author = {{Shapiro}, Stuart L. and {Teukolsky}, Saul A.},
        title = "{Black holes, white dwarfs and neutron stars. The physics of compact objects}",
         year = 1983,
          doi = {10.1002/9783527617661},
       adsurl = {https://scixplorer.org/abs/1983bhwd.book.....S},
  publisher = {Wiley-Interscience}
}

@INPROCEEDINGS{vandenHeuvel1992,
    author = {{van den Heuvel}, E.~P.~J.},
    title = "{Endpoints of stellar evolution: The incidence of stellar mass black holes in the galaxy}",
    booktitle = {Environment Observation and Climate Modelling Through International Space Projects},
    year = 1992,
    editor = {{Guyenne}, T.~D. and {Hunt}, J.~J.},
    publisher = {ESA Publications Division},
    address = {Noordwijk, The Netherlands},
    pages = {29},
    month = jul,
    adsurl = {https://ui.adsabs.harvard.edu/abs/1992eocm.rept...29V}
}

@ARTICLE{Bailyn1998,
       author = {{Bailyn}, Charles D. and {Jain}, Raj K. and {Coppi}, Paolo and {Orosz}, Jerome A.},
        title = "{The Mass Distribution of Stellar Black Holes}",
      journal = {\apj},
         year = 1998,
        month = may,
       volume = {499},
       number = {1},
        pages = {367-374},
          doi = {10.1086/305614},
archivePrefix = {arXiv},
       eprint = {astro-ph/9708032},
 primaryClass = {astro-ph},
       adsurl = {https://scixplorer.org/abs/1998ApJ...499..367B}
}

@ARTICLE{Ozel2010,
       author = {{{\"O}zel}, Feryal and {Psaltis}, Dimitrios and {Narayan}, Ramesh and {McClintock}, Jeffrey E.},
        title = "{The Black Hole Mass Distribution in the Galaxy}",
      journal = {\apj},
         year = 2010,
        month = dec,
       volume = {725},
       number = {2},
        pages = {1918-1927},
          doi = {10.1088/0004-637X/725/2/1918},
archivePrefix = {arXiv},
       eprint = {1006.2834},
 primaryClass = {astro-ph.GA},
       adsurl = {https://scixplorer.org/abs/2010ApJ...725.1918O}
}

@ARTICLE{Abac2024,
       author = {{Abac}, A.~G. and {Abbott}, R. and {Abouelfettouh}, I. and {Acernese}, F. and {Ackley}, K. and {Adhicary}, S. and {Adhikari}, N. and {Adhikari}, R.~X. and {Adkins}, V.~K. and {Agarwal}, D. and et al.},
        title = "{Observation of Gravitational Waves from the Coalescence of a 2.5─4.5 M $_{{\ensuremath{\odot}}}$ Compact Object and a Neutron Star}",
      journal = {\apjl},
         year = 2024,
        month = aug,
       volume = {970},
       number = {2},
          eid = {L34},
        pages = {L34},
          doi = {10.3847/2041-8213/ad5beb},
archivePrefix = {arXiv},
       eprint = {2404.04248},
 primaryClass = {astro-ph.HE},
       adsurl = {https://scixplorer.org/abs/2024ApJ...970L..34A}
}

@ARTICLE{Gelino2003,
       author = {{Gelino}, Dawn M. and {Harrison}, Thomas E.},
        title = "{GRO J0422+32: The Lowest Mass Black Hole?}",
      journal = {\apj},
         year = 2003,
        month = dec,
       volume = {599},
       number = {2},
        pages = {1254-1259},
          doi = {10.1086/379311},
archivePrefix = {arXiv},
       eprint = {astro-ph/0308490},
 primaryClass = {astro-ph},
       adsurl = {https://scixplorer.org/abs/2003ApJ...599.1254G}
}

@ARTICLE{Wang2024,
       author = {{Wang}, Song and {Zhao}, Xinlin and {Feng}, Fabo and {Ge}, Hongwei and {Shao}, Yong and {Cui}, Yingzhen and {Gao}, Shijie and {Zhang}, Lifu and {Wang}, Pei and {Li}, Xue and et al.},
        title = "{A potential mass-gap black hole in a wide binary with a circular orbit}",
      journal = {Nature Astronomy},
         year = 2024,
        month = dec,
       volume = {8},
        pages = {1583-1591},
          doi = {10.1038/s41550-024-02359-9},
archivePrefix = {arXiv},
       eprint = {2409.06352},
 primaryClass = {astro-ph.SR},
       adsurl = {https://scixplorer.org/abs/2024NatAs...8.1583W}
}

@ARTICLE{GAIA2023,
       author = {{Gaia Collaboration} and {Vallenari}, A. and {Brown}, A.~G.~A. and {Prusti}, T. and {de Bruijne}, J.~H.~J. and {Arenou}, F. and {Babusiaux}, C. and {Biermann}, M. and {Creevey}, O.~L. and {Ducourant}, C. and et al.},
        title = "{Gaia Data Release 3. Summary of the content and survey properties}",
      journal = {\aap},
         year = 2023,
        month = jun,
       volume = {674},
          eid = {A1},
        pages = {A1},
          doi = {10.1051/0004-6361/202243940},
archivePrefix = {arXiv},
       eprint = {2208.00211},
 primaryClass = {astro-ph.GA},
       adsurl = {https://scixplorer.org/abs/2023A&A...674A...1G}
}

@ARTICLE{Sartore2010,
       author = {{Sartore}, N. and {Treves}, A.},
        title = "{Probing isolated compact remnants with microlensing}",
      journal = {\aap},
         year = 2010,
        month = nov,
       volume = {523},
          eid = {A33},
        pages = {A33},
          doi = {10.1051/0004-6361/201015060},
archivePrefix = {arXiv},
       eprint = {1009.0005},
 primaryClass = {astro-ph.GA},
       adsurl = {https://scixplorer.org/abs/2010A&A...523A..33S}
}

@ARTICLE{Andres1989,
       author = {{Anders}, E. and {Grevesse}, N.},
        title = "{Abundances of the elements: Meteoritic and solar}",
      journal = {\gca},
         year = 1989,
        month = jan,
       volume = {53},
       number = {1},
        pages = {197-214},
          doi = {10.1016/0016-7037(89)90286-X},
       adsurl = {https://scixplorer.org/abs/1989GeCoA..53..197A}
}

\appendix
\nolinenumbers
\section{Monte Carlo draws and recovery-efficiency weighting}
\label{app:MonteCarlo}

To quantify the differences between the observed mass distributions of Galactic compact objects, we compare three observational samples: 26 BH candidates in \textit{Gaia} binaries \citep{Mazeh2026}, a conservative microlensing sample comprising one previously confirmed isolated BH \citep{Mroz2022}, one ``golden'' BH, and three ``silver'' BH candidates \citep{Kaczmarek2026}, and an extended microlensing sample additionally including three ``bronze'' candidates whose 84th mass percentile exceeds $2.5\,M_\odot$. The individual mass estimates, uncertainties, and observational classifications are provided in Table~\ref{tab:observed_masses}.

To account for the individual, often highly asymmetric mass measurement uncertainties, we generate $10^4$ Monte Carlo realisations of the observational samples. For each object, we approximate its marginal mass posterior using an asymmetric distribution in logarithmic mass space, constructed from the reported 16th, 50th, and 84th mass percentiles ($M_{16}$, $M_{50}$, and $M_{84}$, respectively). In each realisation, we draw a mass according to
\begin{equation}
\ln M = \ln M_{50} +
\begin{cases}
z\,\sigma_{-}, & z < 0,\\
z\,\sigma_{+}, & z \geq 0,
\end{cases}
\end{equation}
where $z$ is drawn from a standard normal distribution and
\begin{equation}
\sigma_{-} = \frac{\ln(M_{50}/M_{16})}{\Phi^{-1}(0.84)}, \qquad
\sigma_{+} = \frac{\ln(M_{84}/M_{50})}{\Phi^{-1}(0.84)},
\end{equation}
with $\Phi^{-1}(0.84)\simeq0.99446$ denoting the 84th percentile of the standard normal distribution. This approach reproduces the reported mass percentiles while preserving the median mass estimate and ensuring positive mass draws. Sample membership remains fixed across all realisations, without imposing additional mass cuts on individual draws.

For the microlensing samples, we additionally assign each mass draw a weight proportional to the inverse of the mass-dependent joint mass--distance recovery fraction of \citet{Pucek2026}. Successful joint recovery requires both the lens mass and distance to be recovered within 20\% of their injected values, providing a more restrictive criterion for reliable lens characterisation than mass-only recovery.

We adopt the recovery fractions for all injected unblended configurations (Fig.~4b of \citealt{Pucek2026}), marginalised over lens distance, and interpolate them in logarithmic mass space, assuming constant values beyond the outermost mass-bin centres. The weight assigned to each sampled mass $M_i$ is
\begin{equation}
    w_i = \frac{\epsilon_{\rm ref}}{\epsilon_{\rm joint}(M_i)},
\end{equation}
where $\epsilon_{\rm ref}$ is the recovery fraction at the highest mass-bin centre. The previously confirmed BH OB110462 is assigned unit weight, as it was identified through a different observational pathway. The adopted weights depend solely on BH mass and do not explicitly account for individual lens distances or mass--distance correlations. Given the similar mass dependence of the joint and mass-only recovery fractions, we expect comparable results under either criterion.

For each realisation, we construct cumulative mass distributions and normalised mass histograms, incorporating the recovery weights for the microlensing samples. The shaded regions in Figs. \ref{fig_mass_distribution}, \ref{fig_mass_distribution_cdf} and ~\ref{fig_BH_masses} indicate the corresponding pointwise 16th--84th percentile intervals, while the central distributions are constructed from the reported central mass estimates, applying the same weighting where appropriate.

We calculate the median mass of each population, the fraction of objects with masses below $8\,M_\odot$, and the difference between the median masses of the \textit{Gaia} and microlensing populations. To characterise the separation between their cumulative mass distributions, we calculate the Kolmogorov--Smirnov distance $D$, defined as the maximum absolute difference between the corresponding cumulative distributions, incorporating the recovery weights for the microlensing samples. The reported statistics correspond to the 50th percentiles of the resulting distributions, with uncertainties given by their 16th--84th percentile intervals. We also calculate the fraction of realisations in which the median mass of BHs in \textit{Gaia} binaries exceeds that of the corresponding microlensing sample.

We emphasise that the Monte Carlo intervals account only for propagated mass measurement uncertainties, not for statistical uncertainties associated with finite sample sizes or uncertainties in the recovery fractions. The fraction of realisations yielding a positive median mass difference is conditional on the adopted samples and should not be interpreted as a formal statistical significance of distinct underlying populations. Furthermore, the recovery fractions of \citet{Pucek2026} were derived using sequential fitting and specific simulation parameter distributions rather than a realistic Galactic lens population. Our weighting therefore provides an approximate correction for mass-dependent parameter recovery, rather than a full correction for observational selection effects.

\section{The impact of core-collapse and natal-kick prescriptions}
\label{app:SN_engines}

\begin{figure}[ht!]
   \centering
   \includegraphics[width=\hsize]{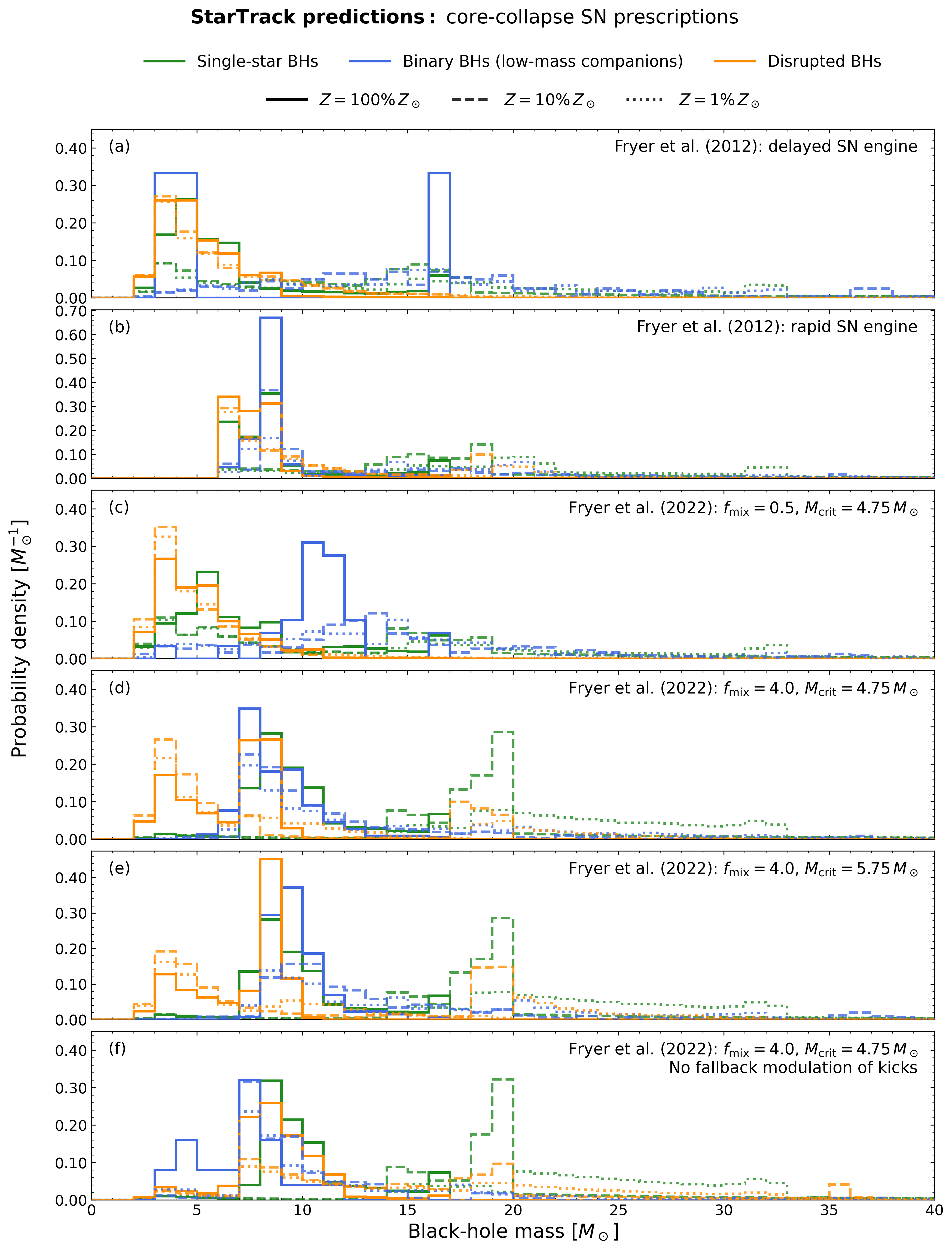}
   \caption{
   Impact of the adopted core-collapse prescription, BH natal-kick 
   treatment, and progenitor metallicity on the intrinsic mass 
   distributions of BHs retained in binaries with low-mass 
   main-sequence companions ($M_{\rm comp}<2\,M_\odot$; blue), 
   isolated BHs originating from disrupted binaries (orange), 
   and BHs formed through single-star evolution (green).
   The panels show predictions obtained using
   (a) the delayed and (b) the rapid SN engines of \citet{Fryer2012}, 
   and the core-collapse prescription of \citet{Fryer2022} with
   (c) $f_{\rm mix}=0.5$ and $M_{\rm crit}=4.75\,M_\odot$,
   (d) $f_{\rm mix}=4.0$ and $M_{\rm crit}=4.75\,M_\odot$,
   (e) $f_{\rm mix}=4.0$ and $M_{\rm crit}=5.75\,M_\odot$, and
   (f) $f_{\rm mix}=4.0$ and $M_{\rm crit}=4.75\,M_\odot$.
   Models in panels (a)--(e) adopt fallback-modulated natal kicks, 
   whereas in panel (f), BH natal kicks are not reduced according 
   to the fallback fraction.
   Solid, dashed, and dotted lines correspond to progenitor 
   metallicities of $Z/Z_\odot=1$, $0.1$, and $0.01$, respectively.
   All distributions are independently normalized over the 
   displayed mass range, using a bin width of $1\,M_\odot$, 
   to highlight differences in their shapes rather than the 
   relative abundances of the three BH populations.
   The predicted distributions are intrinsic and do not account 
   for observational selection effects.
   }
   \label{fig_mass_distribution_SN_engines}
\end{figure}

In Fig.~\ref{fig_mass_distribution_SN_engines}, we explore the sensitivity of our results to the adopted core-collapse prescription, BH natal-kick treatment, and progenitor metallicity. In addition to our two reference models, we consider the rapid and delayed SN engines of \citet{Fryer2012} and alternative parameterizations of the core-collapse prescription of \citet{Fryer2022}.

Despite substantial differences in the predicted BH mass distributions, a common feature across the investigated models adopting fallback-modulated natal kicks is the tendency for BHs originating from disrupted binaries to populate the lower-mass end of the distribution more prominently than those retained in binaries with low-mass companions. Even in the case of the rapid SN engine, which does not produce BHs within the lower mass gap, the mass distribution of BHs originating from disrupted binaries peaks at lower masses than that of BHs retained in binaries. The separation between the two populations is particularly pronounced for the core-collapse prescriptions of \citet{Fryer2022}, although the detailed shapes and locations of the mass peaks depend on the adopted model parameters and progenitor metallicity.

In contrast, removing fallback modulation of BH natal kicks qualitatively changes the predicted mass distributions, reversing the relative mass hierarchy of the two populations, particularly at subsolar metallicities (panel~f). This demonstrates that the preferential formation of lower-mass isolated BHs through binary disruption depends on the adopted relation between BH mass and natal-kick magnitude.

For comparison, we also show the mass distributions of BHs formed through single-star evolution, which may be representative of BHs in wide, non-interacting binaries. These distributions generally exhibit a stronger metallicity dependence, extending towards higher masses at subsolar metallicities. However, the position of the mass peak, particularly at solar metallicity, is sensitive to the adopted core-collapse prescription, with delayed-type engines favouring lower BH masses. 

\section{Orbital properties of BH binaries and their progenitors}
\label{app:orbital_properties}

\begin{figure}[ht!]
    \centering
    \includegraphics[width=\hsize]{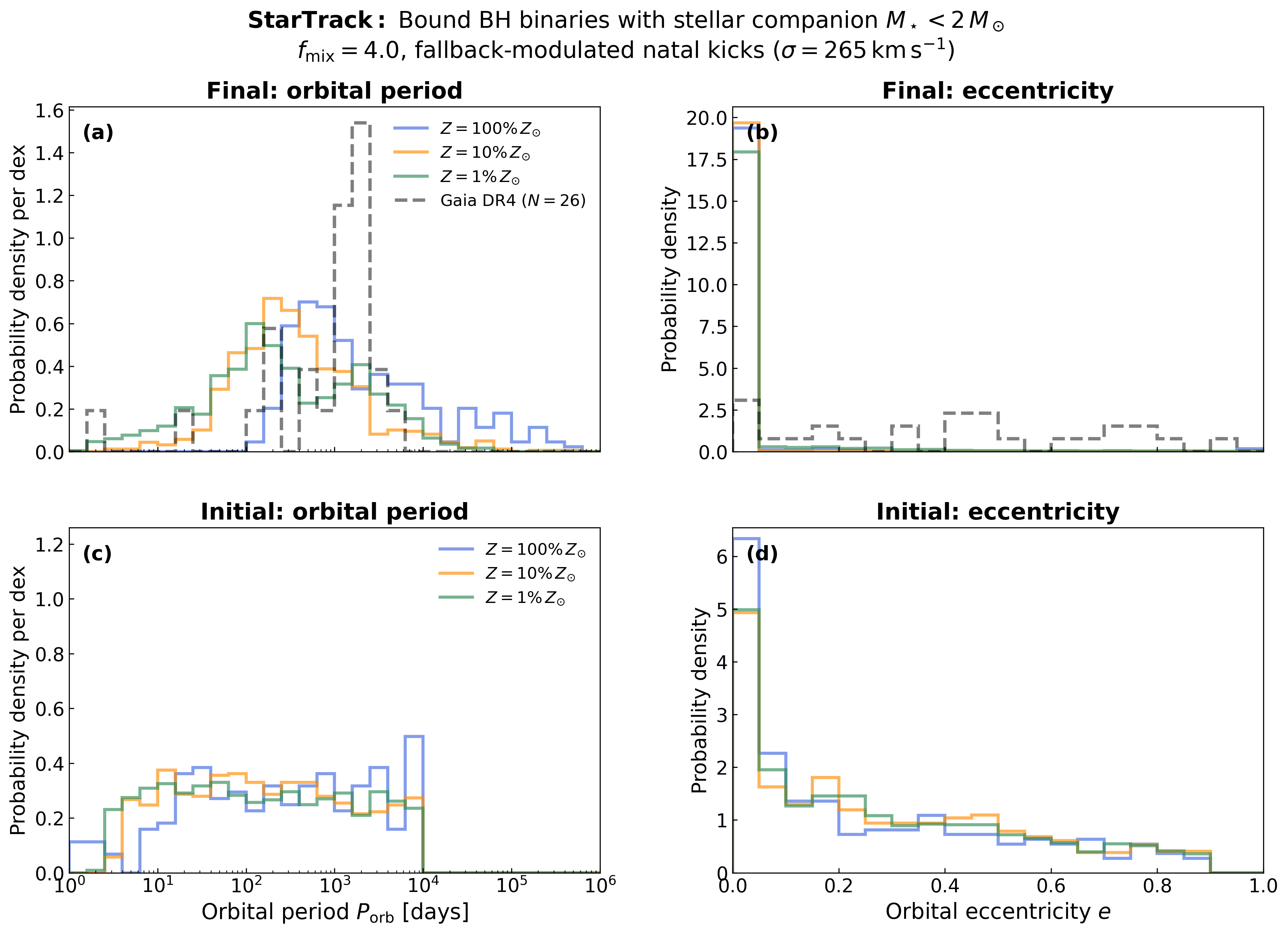}
    \caption{
    Intrinsic distributions of orbital periods (left panels) 
    and eccentricities (right panels) predicted by the 
    \texttt{StarTrack} population-synthesis models.
    The upper panels (Final) show the orbital properties of 
    surviving BH binaries with companions of masses 
    $M_\star<2\,M_\odot$, including white dwarf companions, 
    while the lower panels (Initial) show the corresponding 
    orbital properties of their progenitor binaries at the ZAMS.
    Blue, orange, and green solid lines correspond to progenitor 
    metallicities of $Z/Z_\odot=1.0$, $0.1$, and $0.01$, 
    respectively.
    All models adopt the core-collapse prescription of 
    \citet{Fryer2022} with $f_{\rm mix}=4.0$ and fallback-modulated 
    natal kicks drawn from a Maxwellian distribution with 
    $\sigma=265\,\mathrm{km\,s^{-1}}$ prior to fallback reduction.
    The grey dashed histograms in the upper panels show the 
    observed distributions of the 26 BH binaries identified 
    in \textit{Gaia} DR4 \citep{Mazeh2026}, constructed using 
    the central estimates of their orbital parameters.
    The predicted distributions are intrinsic and do not 
    account for observational selection effects.
    }
    \label{fig_orbital_distributions}
\end{figure}

\begin{figure}[ht!]
    \centering
    \includegraphics[width=\hsize]{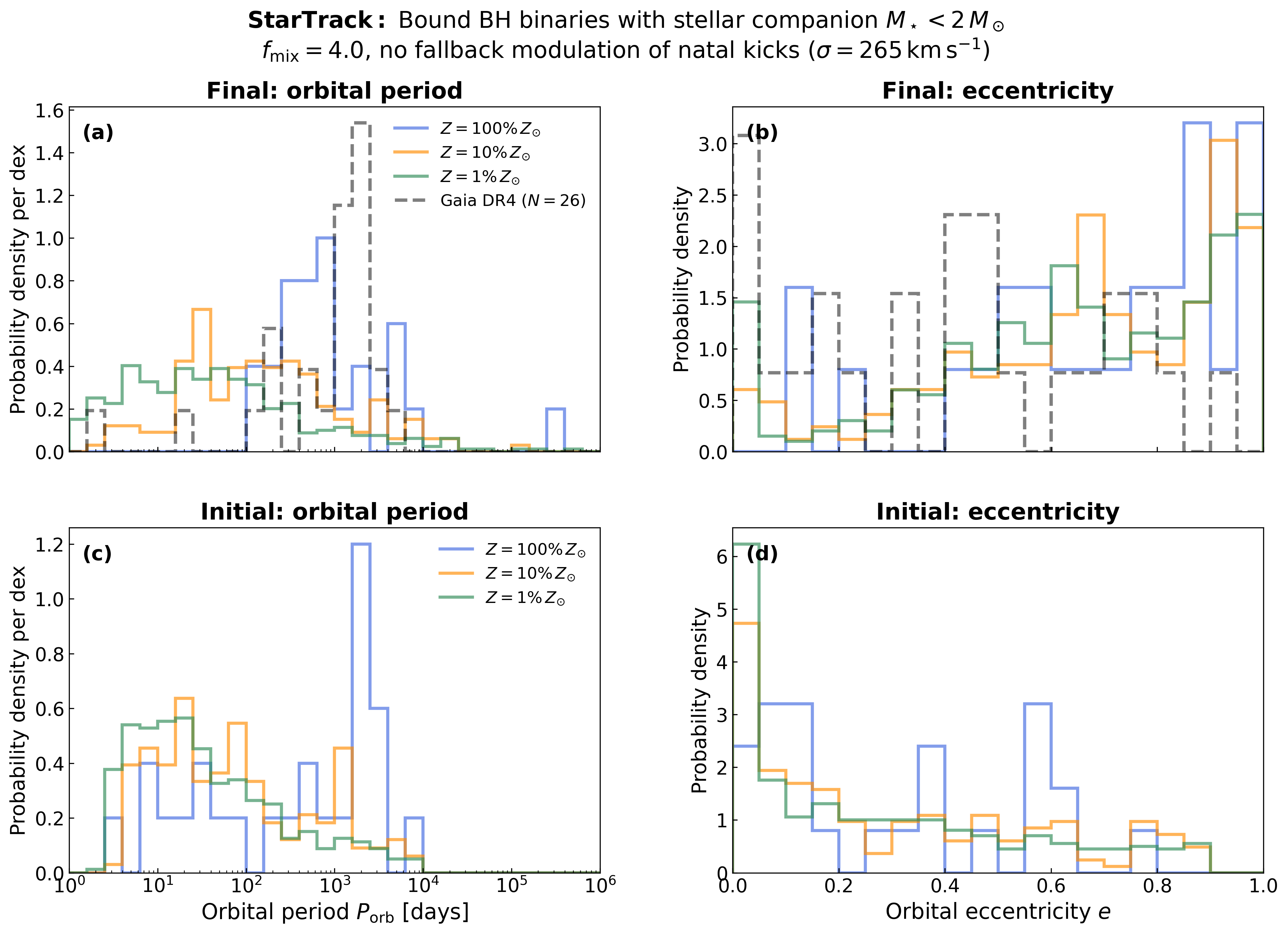}
    \caption{
    Same as Fig.~\ref{fig_orbital_distributions}, but for models 
    in which BH natal kicks are not reduced according to the 
    fallback fraction.
    Instead, BHs receive natal kicks drawn directly from a 
    Maxwellian distribution with 
    $\sigma=265\,\mathrm{km\,s^{-1}}$, irrespective of the 
    fallback fraction.
    The adopted core-collapse prescription, progenitor 
    metallicities, binary selection criteria, and observational 
    sample remain unchanged.
    The lower panels use the same vertical axis limits as 
    those in Fig.~\ref{fig_orbital_distributions} to facilitate 
    a direct comparison of the progenitor orbital distributions 
    between the two natal-kick prescriptions.
    Note the different vertical axis scales in the upper-right 
    panels of the two figures.
    }
    \label{fig_orbital_distributions_no_fb}
\end{figure}

In Figs.~\ref{fig_orbital_distributions} and \ref{fig_orbital_distributions_no_fb}, we compare the orbital-period and eccentricity distributions of BH binaries predicted by our two reference population-synthesis models with those of the 26 BH binaries identified in \textit{Gaia} DR4 \citep{Mazeh2026}. We additionally show the initial orbital properties of their progenitor binaries at the zero-age main sequence (ZAMS). To generate the population we adopt a three-part power-law initial mass function with a high-mass slope of $\alpha_3=-2.3$ \citep{2002Sci...295...82K}. The initial binary properties follow \citet{Sana1207}, with an extended orbital-period range \citep{2015ApJ...814...58D}: a flat mass-ratio distribution over $q_\star\in[0.08\,M_\odot/M_1,1]$, orbital periods distributed as $f(\log_{10}P)\propto(\log_{10}P)^{-0.55}$ over $0.15\leq\log_{10}(P/{\rm day})\leq5.5$, and eccentricities following $f(e)\propto e^{-0.42}$ over $0\leq e\leq0.9$.

While the predicted orbital-period distributions overlap with the observed distribution, the models adopting fallback-modulated natal kicks exhibit a broad peak at periods of $10^2$--$10^3$ days, whereas the observed systems show a more pronounced accumulation at longer periods of approximately $(1$--$2)\times10^3$ days. Removing fallback modulation introduces a stronger metallicity dependence, with surviving BH binaries preferentially occupying shorter orbital periods at subsolar metallicities. We caution, however, that our binary-evolution models rely on simplified prescriptions. In particular, the geometry of mass and angular momentum loss, as well as the detailed internal structure of the stellar progenitors, remain poorly constrained but can significantly affect the resulting orbital-period distributions \citep{Olejak2026}.

The two natal-kick prescriptions produce strikingly different eccentricity distributions. Efficient orbital circularization during tidal interactions and Roche-lobe overflow (RLOF), combined with fallback-modulated BH natal kicks, yields a population dominated by nearly circular orbits, failing to reproduce the moderate and high eccentricities of the observed systems (Fig.~\ref{fig_orbital_distributions}). Removing fallback modulation produces a broader eccentricity distribution, but with a pronounced excess of highly eccentric systems ($e\gtrsim0.8$; Fig.~\ref{fig_orbital_distributions_no_fb}). However, observational selection effects may reduce the representation of highly eccentric systems in the \textit{Gaia} sample \citep{Wu2025, Mazeh2026}.

Interestingly, the observed eccentricity distribution more closely resembles the initial distributions of the simulated progenitor binaries than the final distributions obtained with either natal-kick prescription. If the observed systems experienced RLOF or other forms of binary-induced mass loss, orbital circularization may have been less efficient than assumed in our models. Alternatively, the observed eccentricities may reflect particular combinations of BH natal-kick magnitudes and orientations or the effects of mass transfer in eccentric orbits \citep{Xu2026}. A fraction of the observed systems may also originate from dynamical interactions in stellar clusters \citep{Rastello2023,Pina2026b} or be affected by hierarchical triple evolution \citep{Li2024,ElBadry2026}.

\section{Individual compact-object masses and orbital parameters}
\label{app:observed_masses}

\begin{figure}[ht!]
   \centering
   \includegraphics[width=\hsize]{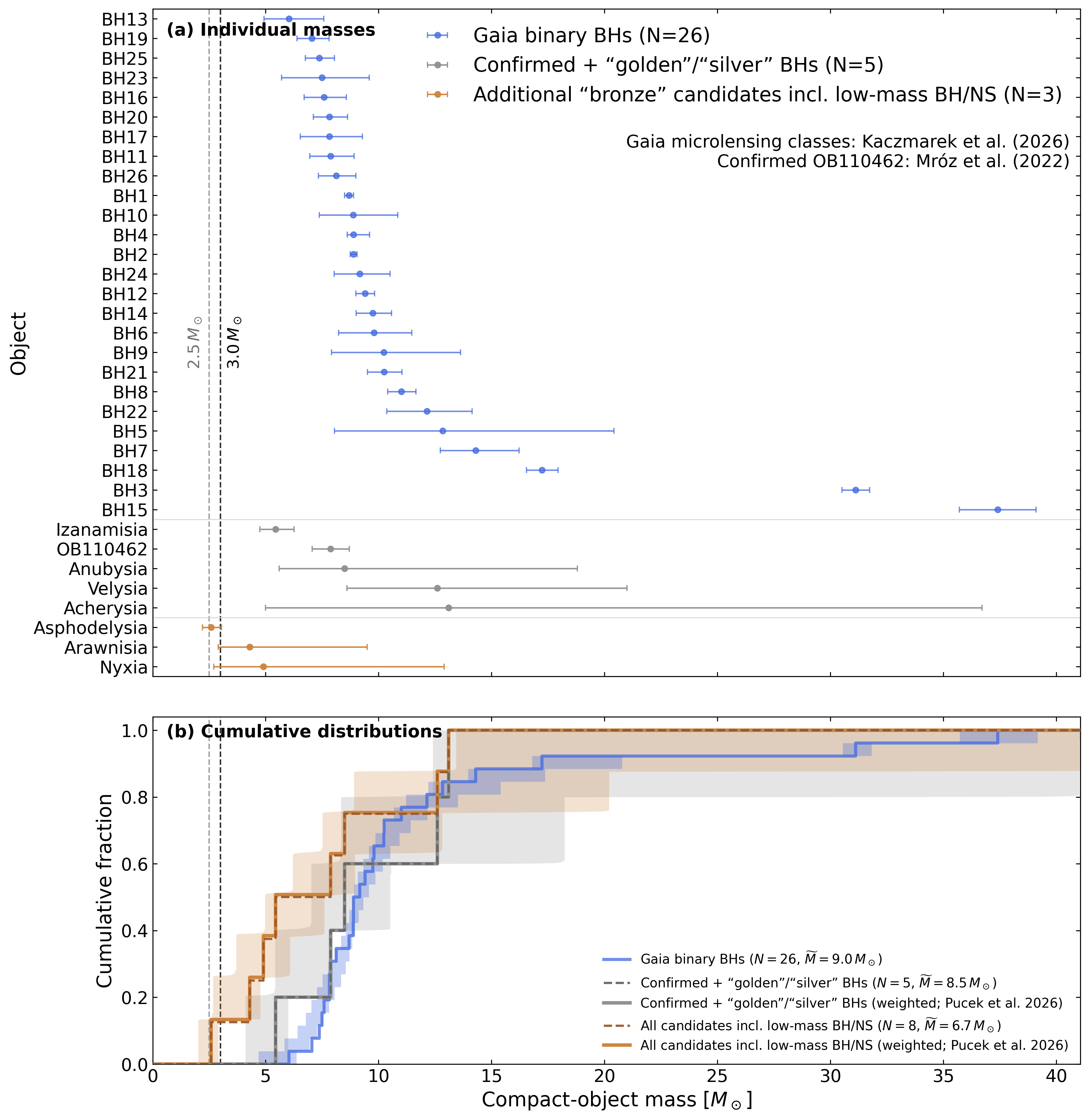}
   \caption{
\textit{Upper panel:} Individual mass estimates of Galactic BH candidates identified in \textit{Gaia} binaries (blue) and through gravitational microlensing (silver and bronze). The observational sample comprises 26 BH candidates in binaries and eight isolated compact-object candidates. The silver markers correspond to the five objects comprising the conservative microlensing sample, while the bronze markers indicate the three additional lower-confidence candidates included in the extended sample. The markers indicate the reported central mass estimates, while the horizontal error bars represent the corresponding 16th--84th percentile intervals. The vertical dashed lines mark reference masses of $2.5\,M_\odot$ and $3\,M_\odot$.
\textit{Lower panel:} Cumulative mass distributions of BH candidates in \textit{Gaia} binaries (blue), the conservative microlensing sample of five objects (silver), and the extended microlensing sample of eight objects (bronze). Solid lines show the empirical cumulative distributions constructed from the reported central mass estimates, with the microlensing distributions weighted by the inverse of the mass-dependent joint mass–distance recovery fractions of \citet{Pucek2026}. The corresponding darker dashed lines show the unweighted microlensing distributions. Shaded regions represent the pointwise 16th--84th percentile intervals obtained from $10^4$ Monte Carlo realizations propagating individual asymmetric mass uncertainties (Appendix~\ref{app:MonteCarlo}).}
   \label{fig_BH_masses}
\end{figure}

In Table~\ref{tab:observed_masses}, we list the individual compact-object mass estimates and their associated uncertainties for the 26 \textit{Gaia} BH binaries and eight microlensing BHs and BH/NS candidates used to construct the observational mass distributions analysed in this work. For the BH binaries, we additionally provide their orbital periods and eccentricities, as reported by \citet{Mazeh2026}. For the microlensing events, we indicate their observational quality classifications (``golden'', ``silver'', and ``bronze'') following \citet{Kaczmarek2026}. The mass estimate for the previously confirmed isolated BH OGLE-2011-BLG-0462 is adopted from \citet{Mroz2022}.

Our conservative microlensing sample comprises five objects: the previously confirmed isolated BH OGLE-2011-BLG-0462, one ``golden'' BH, and three ``silver'' BH candidates. The extended sample additionally includes three ``bronze'' candidates whose 84th mass percentile exceeds $2.5\,M_\odot$, including a low-mass candidate potentially located within the putative lower mass gap. By considering these two samples separately, we assess the sensitivity of the inferred mass distribution of isolated BHs to the inclusion of lower-confidence microlensing candidates. The individual mass estimates and corresponding cumulative mass distributions are presented in Fig.~\ref{fig_BH_masses}.

\begin{table}
\centering
\caption{Compact-object mass estimates adopted in our
observational mass distributions. For the \textit{Gaia}
BH binaries, we also provide the orbital periods and
eccentricities, adopted from \citet{Mazeh2026}.
For the \textit{Gaia} microlensing events, the quoted masses
correspond to the 50th percentile, with uncertainties given
by the 16th and 84th percentiles of the inferred mass
posteriors. The mass estimates and the golden, silver,
and bronze classifications are adopted from
\citet{Kaczmarek2026}. We additionally include the previously
confirmed isolated BH OGLE-2011-BLG-0462 (OB110462),
adopting the mass estimate from \citet{Mroz2022}.
Our conservative BH sample comprises two confirmed BHs
and three silver BH candidates. The extended BH/NS sample
additionally includes three bronze candidates whose
84th mass percentile exceeds $2.5\,M_\odot$.}
\label{tab:observed_masses}
\begin{tabular}{lccc}
\hline\hline
\multicolumn{4}{c}{\textit{Gaia} BH binaries} \\
\hline
Object & $M_{\rm BH}\,[M_\odot]$
       & $P_{\rm orb}\,[{\rm days}]$ & $e$ \\
\hline
BH1  & $8.69^{+0.20}_{-0.20}$   & 185.425    & 0.432275 \\
BH2  & $8.89^{+0.15}_{-0.15}$   & 1276.85    & 0.51744  \\
BH3  & $31.11^{+0.62}_{-0.60}$  & 4399.63    & 0.7393   \\
BH4  & $8.89^{+0.71}_{-0.28}$   & 1.877802   & 0.031    \\
BH5  & $12.84^{+7.58}_{-4.80}$  & 1174       & 0.79     \\
BH6  & $9.80^{+1.67}_{-1.57}$   & 2951       & 0.49     \\
BH7  & $14.30^{+1.92}_{-1.57}$  & 1821       & 0.19     \\
BH8  & $11.01^{+0.64}_{-0.61}$  & 1828       & 0.48     \\
BH9  & $10.23^{+3.39}_{-2.32}$  & 1333.3     & 0.64     \\
BH10 & $8.88^{+1.97}_{-1.50}$   & 1820       & 0.15     \\
BH11 & $7.87^{+1.05}_{-0.92}$   & 164.13     & 0.66     \\
BH12 & $9.40^{+0.42}_{-0.41}$   & 1790.3     & 0.426    \\
BH13 & $6.03^{+1.54}_{-1.10}$   & 1147       & 0.19     \\
BH14 & $9.74^{+0.83}_{-0.73}$   & 1237.0     & 0.21     \\
BH15 & $37.40^{+1.70}_{-1.70}$  & 2620.7     & 0.490    \\
BH16 & $7.59^{+0.98}_{-0.88}$   & 925.48     & 0.90     \\
BH17 & $7.82^{+1.47}_{-1.29}$   & 21.6491217 & 0.002    \\
BH18 & $17.23^{+0.71}_{-0.68}$  & 1902       & 0.06     \\
BH19 & $7.05^{+0.76}_{-0.66}$   & 621.99     & 0.04     \\
BH20 & $7.82^{+0.81}_{-0.71}$   & 585.95     & 0.43     \\
BH21 & $10.24^{+0.79}_{-0.73}$  & 172.78     & 0.03     \\
BH22 & $12.14^{+2.00}_{-1.78}$  & 104.20     & 0.71     \\
BH23 & $7.49^{+2.10}_{-1.78}$   & 2144       & 0.85     \\
BH24 & $9.16^{+1.35}_{-1.13}$   & 2117       & 0.76     \\
BH25 & $7.37^{+0.67}_{-0.61}$   & 1397       & 0.32     \\
BH26 & $8.13^{+0.87}_{-0.79}$   & 1984.4     & 0.340    \\
\hline\hline
\multicolumn{4}{c}{Microlensing BHs and candidates} \\
\hline
Object & $M\,[M_\odot]$ & \multicolumn{2}{c}{Category} \\
\hline
\multicolumn{4}{l}{\textit{Confirmed BHs}} \\
OB110462
    & $7.88\pm0.82$
    & \multicolumn{2}{c}{Confirmed} \\
Izanamisia
    & $5.44^{+0.82}_{-0.70}$
    & \multicolumn{2}{c}{Golden} \\
\hline
\multicolumn{4}{l}{\textit{BH candidates}} \\
Acherysia
    & $13.1^{+23.6}_{-8.1}$
    & \multicolumn{2}{c}{Silver} \\
Velysia
    & $12.6^{+8.4}_{-4.0}$
    & \multicolumn{2}{c}{Silver} \\
Anubysia
    & $8.5^{+10.3}_{-2.9}$
    & \multicolumn{2}{c}{Silver} \\
\hline
\multicolumn{4}{l}{\textit{Additional BH/NS candidates}} \\
Nyxia
    & $4.9^{+8.0}_{-2.2}$
    & \multicolumn{2}{c}{Bronze} \\
Arawnisia
    & $4.3^{+5.2}_{-1.4}$
    & \multicolumn{2}{c}{Bronze} \\
Asphodelysia
    & $2.59^{+0.45}_{-0.38}$
    & \multicolumn{2}{c}{Bronze} \\
\hline
\end{tabular}
\end{table}

\nolinenumbers

\end{document}